\documentclass[11pt]{article}
\usepackage[preprint]{acl}
\usepackage{times}
\usepackage{latexsym}
\usepackage{anyfontsize}
\usepackage[T1]{fontenc}
\usepackage[utf8]{inputenc}
\usepackage{microtype}
\usepackage{graphicx}
\usepackage{capt-of}
\usepackage{booktabs,tabularx,multirow}
\usepackage{amsmath,amssymb}
\usepackage{xcolor,colortbl}
\usepackage{tikz}
\usepackage{tcolorbox}
\usetikzlibrary{arrows.meta,positioning}
\usepackage{enumitem}
\usepackage{url}
\definecolor{bestblue}{HTML}{BDD6EE}
\definecolor{secondblue}{HTML}{E9F2F9}
\definecolor{archgray}{HTML}{F2F2F2}
\definecolor{inkblue}{HTML}{254B70}
\newcommand{\bestscore}[1]{\cellcolor{bestblue}\textbf{#1}}
\newcommand{\secondscore}[1]{\cellcolor{secondblue}\underline{#1}}
\newcommand{\pending}{\textcolor{gray}{\textemdash}}

\newcolumntype{Y}{>{\centering\arraybackslash}X}
\title{Can Text-LLMs Directly Read and Write Audio?\\
A Cross-Domain Auditory Check-up for Frontier Models}
\author{
  Changhao Pan\textsuperscript{*}, Xueyi Pu\textsuperscript{*}, Yifu Chen\textsuperscript{*}, Ruiqi Li, Yu Zhang, Tianxiang Li,\\
  \textbf{Chun Wang, Shengpeng Ji, Zhuan Zhou, Ke Lei, Zhou Zhao\textsuperscript{\textdagger}}\\
  Zhejiang University\\
  \texttt{panch@zju.edu.cn}, \texttt{zhaozhou@zju.edu.cn}\\
  {\small\textsuperscript{*}\,Equal contribution.\quad\textsuperscript{\textdagger}\,Corresponding author.}\\
  {\normalsize\bfseries
    \href{https://github.com/MM-Speech/AudioGram}{Code}\enspace\textperiodcentered\enspace
    \href{https://david-pigeon.github.io/audiogram_proj_page/}{Project Page}\enspace\textperiodcentered\enspace
    \href{https://huggingface.co/datasets/DavidPigeon/AudioGram}{Dataset}}
}
\begin{document}
\raggedbottom
\makeatletter
\ifacl@anonymize
  \setlength\titlebox{5.0\baselineskip}
\else
  \setlength\titlebox{10.0\baselineskip}
\fi
\let\audiogram@orig@maketitle\@maketitle
\renewcommand{\@maketitle}{%
  \audiogram@orig@maketitle
  \vspace{-0.8em}
  \begingroup
\captionsetup{hypcap=false}
\begin{center}
  \includegraphics[width=\textwidth]{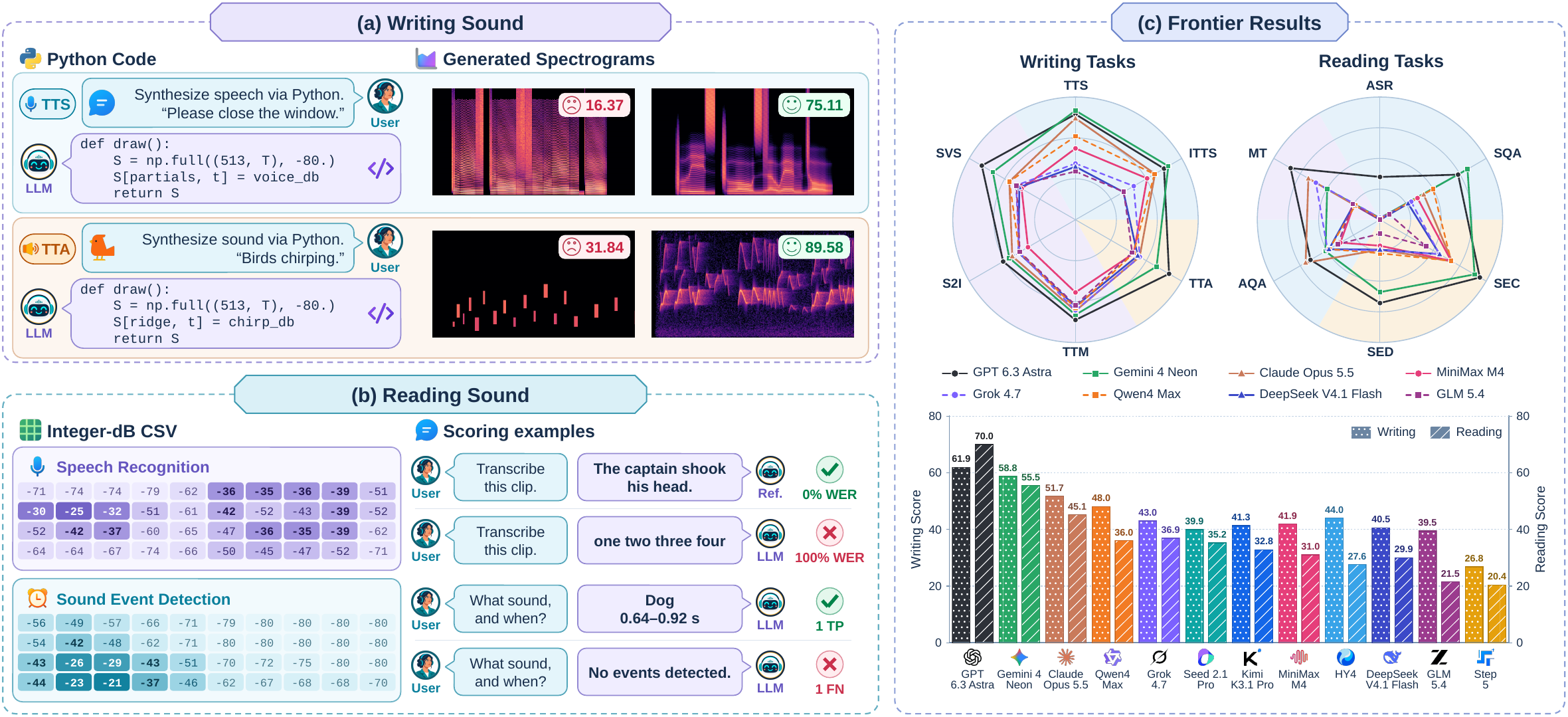}
\end{center}
\vspace{-0.75em}
\captionof{figure}{\textbf{AudioGram at a glance.} (a) Models write Python programs to synthesize sound. (b) Models read numerical spectrograms to understand audio. (c) Performance of representative LLMs across 12 AudioGram tasks.}
\label{fig:teaser}
\endgroup

  \vspace{0.7em}
}
\makeatother
\maketitle
\begin{abstract}
Frontier large language models (LLMs) possess rich acoustic knowledge, yet can they truly read and write sound?
We introduce \textbf{AudioGram}, a benchmark with 618 cases across 12 tasks in speech, general audio, and music.
Through a unified text-only interface, LLMs read spectrograms and write executable programs to synthesize sound without additional training or specialized audio models at inference time.
Our automated evaluation uses human-verified annotations for understanding and combines specialist audio evaluators with rubric-based judging to separately assess perceptual quality and instruction adherence.
Among 23 frontier LLMs, GPT~6.3 Astra leads in both generation and understanding.
We observe domain-dependent asymmetries in reading and writing sound.
The vast majority of models perform better at speech synthesis than at speech transcription, while the opposite trend emerges in music.
These asymmetries reveal a broader capability gap: LLMs exhibit promising acoustic modeling abilities yet struggle to recover semantic content.
Further experiments reveal that specialized renderers improve acoustic quality but can compromise content fidelity.
Surprisingly, higher-resolution spectrogram images underperform numerical spectrograms, while native audio improves speech perception at the expense of fine-grained acoustic sensitivity.
Our findings highlight the need for more general and balanced auditory intelligence in LLMs.
\end{abstract}

\section{Introduction}
\label{sec:intro}

Frontier large language models (LLMs) combine broad world knowledge with strong reasoning and coding abilities, motivating growing efforts to ground them in physical perception and interaction across vision, video, 3D modeling, and robotics~\citep{sharma2024visioncheckup,yang2025omnisvg,chen2026code2video,yang2026p3d,liang2023codeaspolicies}.
Sound is also a vital medium for perception and interaction.
While a language model can readily explain how a trumpet differs from a violin in timbre, it remains unclear to what extent this declarative knowledge translates into understanding and constructing real sound.
In short, can LLMs truly ``read'' and ``write'' sound through text alone?

Answering this question requires distinguishing where these abilities come from.
Standard audio benchmarks evaluate models with their dedicated audio pathways in place~\citep{wang2025audiobench,sakshi2025mmau}.
We instead investigate how effectively LLMs can translate their acoustic knowledge into auditory understanding and generation through text alone.
To this end, models read numerical spectrograms and write synthesis programs without additional training or specialized audio models at inference time.

Recent studies have provided preliminary evidence of these capabilities through programmatic sound synthesis~\citep{anbazhagan2025probing,chu2026spectrobench} and visual spectrogram understanding~\citep{dixit2024spectrogram,loakman2025seeing,chu2026spectrobench}.
However, the broader boundaries of auditory intelligence in LLMs remain underexplored.
Are LLMs equally proficient at reading and writing sound, and does this balance hold across speech, general audio, and music?
More fundamentally, does their ability to model acoustic structure extend to recovering semantic content and controlling auditory expression?

To answer these questions, we introduce \textbf{AudioGram}, a benchmark covering 12 tasks and 618 test cases across speech, general audio, and music.
These tasks probe three dimensions of auditory intelligence: acoustic modeling, semantic recovery, and expressive control.
Through a unified text interface, models read numerical spectrograms and write Python programs for spectrogram synthesis.
We evaluate understanding against human-verified annotations and combine specialist audio evaluators with rubric-based judging to independently assess instruction adherence and perceptual quality in generation.

We evaluate 23 frontier LLMs from 12 families on AudioGram.
Many models demonstrate emerging capabilities in both auditory understanding and generation, with GPT~6.3 Astra leading in both directions.
However, their relative strengths vary sharply across domains.
An external recognizer transcribes Gemini~4 Neon's synthesized English speech with a word error rate of just 6.0\%. However, when Neon itself transcribes English speech from numerical spectrograms, it fails to produce reliable results.
This pattern reverses in music, where flagship models such as GPT~6.3 Astra and Claude Opus~5.5 recover pitches and note onsets more accurately than they reproduce them from scores.
Overall, our results suggest that LLMs have developed basic acoustic modeling capabilities, while considerable room for improvement remains in semantic recovery.

To better understand what shapes these capabilities, we further investigate synthesis interfaces, input modalities, and model scale.
We find that specialized renderers improve acoustic quality but can compromise content fidelity.
Surprisingly, higher-resolution spectrogram images underperform numerical spectrograms on average across all six understanding tasks.
Even native audio introduces a trade-off between semantic recovery and acoustic precision.
For GPT~6.3 Astra, switching from numerical spectrograms to native audio raises its ASR score from 34.87 to 98.31 but reduces music transcription F1 from 84.17\% to 8.80\%.
Scaling experiments on Qwen3 further reveal that sound effect generation improves substantially by 4B, whereas intelligible speech synthesis remains challenging even at 32B.

Our main contributions are threefold:
\begin{itemize}
  \item We introduce \textbf{AudioGram}, a cross-domain benchmark for reading and writing sound through a unified text-only spectrogram interface, spanning 12 tasks and 618 cases.
  \item We develop an automated evaluation protocol that assesses auditory understanding and disentangles perceptual quality from instruction adherence in generation.
  \item Across 23 frontier LLMs, we reveal domain-dependent asymmetries in auditory capabilities and a persistent gap between acoustic modeling and semantic recovery.
\end{itemize}

\section{Related Work}
\label{sec:related}

\DeclareRobustCommand{\iconSpeech}{\tikz[baseline=-0.5ex,x=0.095em,y=0.095em]{%
  \fill (1.8,0.5) -- (1.8,4.2) arc (180:0:2.2) -- (6.2,0.5) arc (0:-180:2.2) -- cycle;
  \draw[line width=0.65pt,line cap=round] (0.2,1.2) arc (-180:0:3.8);
  \draw[line width=0.65pt,line cap=round] (4,-2.6) -- (4,-4.8);
  \draw[line width=0.65pt,line cap=round] (2.0,-4.8) -- (6.0,-4.8);}}
\DeclareRobustCommand{\iconSound}{\tikz[baseline=-0.5ex,x=0.095em,y=0.095em]{%
  \fill (0,-2.0) rectangle (2.4,2.0) (2.4,-2.0) -- (5.8,-4.8) -- (5.8,4.8) -- (2.4,2.0) -- cycle;
  \draw[line width=0.6pt,line cap=round] (7.2,-2.2) arc (-40:40:3.4);
  \draw[line width=0.6pt,line cap=round] (9.0,-3.7) arc (-40:40:5.4);}}
\DeclareRobustCommand{\iconMusic}{\tikz[baseline=-0.5ex,x=0.095em,y=0.095em]{%
  \fill (1.5,-3.6) ellipse (1.7 and 1.25);
  \fill (7.5,-2.6) ellipse (1.7 and 1.25);
  \draw[line width=0.65pt] (2.9,-3.4) -- (2.9,4.2) -- (8.9,5.4) -- (8.9,-2.4);
  \draw[line width=1.35pt] (2.9,4.1) -- (8.9,5.3);}}
\DeclareRobustCommand{\iconText}{\tikz[baseline=-0.6ex,x=0.1em,y=0.1em]{%
  \draw[line width=0.5pt,fill=white] (0,-5) rectangle (8,6); \foreach \y in {3.3,1.3,-0.7,-2.7}{\draw[line width=0.5pt] (1.6,\y)--(6.4,\y);}}}
\DeclareRobustCommand{\iconImage}{\tikz[baseline=-0.6ex,x=0.1em,y=0.1em]{%
  \draw[line width=0.5pt,fill=white] (0,-5) rectangle (11,6); \fill (2.8,3.2) circle (1.1);
  \fill (1,-4) -- (4.5,0.5) -- (6.5,-1.5) -- (8,0) -- (10,-4) -- cycle;}}
\DeclareRobustCommand{\iconAudio}{\tikz[baseline=-0.6ex,x=0.1em,y=0.1em]{%
  \fill (0,-2) rectangle (2.5,2) (2.5,-2) -- (6,-5) -- (6,5) -- (2.5,2) -- cycle;
  \draw[line width=0.5pt] (7.4,-2.4) arc (-40:40:3.6); \draw[line width=0.5pt] (9.2,-4) arc (-40:40:5.6);}}
\begin{table*}[t]
\centering
\caption{Comparison of \textbf{AudioGram} with representative audio benchmarks. Domain icons denote speech (\iconSpeech), general audio (\iconSound), and music (\iconMusic); medium icons denote audio (\iconAudio), image (\iconImage), and text (\iconText). \textbf{Representation} and \textbf{Medium} specify the acoustic interface and interaction modality; \textbf{Decoupled} indicates decoupled evaluation.}
\label{tab:benchmark-comparison}
\fontsize{8.2}{9.8}\selectfont
\setlength{\tabcolsep}{5.2pt}
\renewcommand{\arraystretch}{1.14}
\begin{tabular}{@{}lccccclccr@{}}
\toprule
\multirow{2}{*}{\textbf{Benchmark}} & \multicolumn{3}{c}{\textbf{Domains}} & \multicolumn{2}{c}{\textbf{Direction}} & \multirow{2}{*}{\textbf{Representation}} & \multirow{2}{*}{\textbf{Medium}} & \multirow{2}{*}{\textbf{Decoupled}} & \multirow{2}{*}{\textbf{\#Tasks}} \\
\cmidrule(lr){2-4}\cmidrule(lr){5-6}
 & \iconSpeech & \iconSound & \iconMusic & \textbf{Read} & \textbf{Write} & & & & \\
\midrule
AudioBench~\citep{wang2025audiobench} & $\checkmark$ & $\checkmark$ & $\times$ & $\checkmark$ & $\times$ & Waveform & \iconAudio & $\times$ & 8 \\
MMAU~\citep{sakshi2025mmau} & $\checkmark$ & $\checkmark$ & $\checkmark$ & $\checkmark$ & $\times$ & Waveform & \iconAudio & $\times$ & 27 \\
\midrule
AuditoryBench++~\citep{ok2026auditorybench} & $\checkmark$ & $\checkmark$ & $\checkmark$ & $\times$ & $\times$ & Text QA & \iconText & $\times$ & 5 \\
\midrule
\citet{dixit2024spectrogram} & $\times$ & $\checkmark$ & $\times$ & $\checkmark$ & $\times$ & Spectrogram & \iconImage & $\times$ & 1 \\
Seeing isn't Hearing~\citep{loakman2025seeing} & $\checkmark$ & $\times$ & $\times$ & $\checkmark$ & $\times$ & Spectrogram & \iconImage & $\times$ & 1 \\
LilyBench~\citep{spanio2026can} & $\times$ & $\times$ & $\checkmark$ & $\checkmark$ & $\checkmark$ & Symbolic Score & \iconText & $\times$ & 11 \\
\citet{anbazhagan2025probing} & $\checkmark$ & $\checkmark$ & $\checkmark$ & $\times$ & $\checkmark$ & DSP Code & \iconText & $\times$ & 3 \\
SpectroBench~\citep{chu2026spectrobench} & $\checkmark$ & $\times$ & $\checkmark$ & $\checkmark$ & $\checkmark$ & Spectrogram & \iconImage & $\times$ & 2 \\
\midrule
\textbf{AudioGram (Ours)} & $\checkmark$ & $\checkmark$ & $\checkmark$ & $\checkmark$ & $\checkmark$ & \textbf{Spectrogram} & \iconText & $\checkmark$ & \textbf{12} \\
\bottomrule
\end{tabular}
\end{table*}

\subsection{Audio Benchmarks for LLMs}
\label{sec:rel-bench}

Existing benchmarks evaluate the auditory capabilities of LLMs from complementary perspectives.
AudioBench~\citep{wang2025audiobench} and MMAU~\citep{sakshi2025mmau,yang2024airbench,kumar2026mmaupro} assess understanding and reasoning over audio inputs.
For generation, InstructTTSEval~\citep{huang2025instructttseval} evaluates fine-grained speech control, while GASA~\citep{zhang2026gasa} assesses instruction adherence through structured evaluation.
Text-only benchmarks such as AuditoryBench++ probe auditory commonsense without acoustic input~\citep{ok2026auditorybench,ngo2024hear,lu2026auditory}.
Recent studies further explore whether LLMs can interpret spectrogram images~\citep{dixit2024spectrogram,loakman2025seeing}, manipulate symbolic music scores~\citep{spanio2026can}, or synthesize sound through code~\citep{anbazhagan2025probing}.
Concurrent SpectroBench~\citep{chu2026spectrobench} evaluates VLMs on reading images and writing programs to synthesize speech and melodies.
AudioGram shares a similar generation interface while presenting numerical spectrograms entirely as text for understanding.
It extends evaluation to continuous speech, general audio, and expressive synthesis, with separate assessments of perceptual quality and instruction adherence.

\subsection{Audio Modeling through Text}
\label{sec:rel-code}

LLMs have been increasingly explored for audio generation at different levels of abstraction.
AudioGPT~\citep{huang2024audiogpt} and WavJourney~\citep{liu2025wavjourney} orchestrate specialized audio models through natural language instructions.
ChatMusician~\citep{yuan2024chatmusician} generates symbolic music in ABC notation, leaving acoustic realization to external renderers.
Other studies enable LLMs to directly synthesize sound through executable programs in visual dataflow languages~\citep{zhang2024audioprogramming}, Sonic Pi~\citep{kouteili2025alignment}, Csound~\citep{shi2026cstore}, and Python~\citep{anbazhagan2025probing}.

For audio understanding, recent studies investigate explicit acoustic representations.
Mel-LLM~\citep{fan2026llm} learns to interpret Mel-spectrogram patches through a trainable linear projection, while TextPA~\citep{chen2025readtohear} converts acoustic features into textual descriptions for zero-shot pronunciation assessment.
AudioGram adopts magnitude spectrograms as a shared acoustic representation for both directions.
Models directly read quantized spectral values as text and write executable programs to construct spectrograms, without additional training.

\section{AudioGram}
\label{sec:benchmark}

\begin{figure*}[t]
\centering
\includegraphics[width=\textwidth]{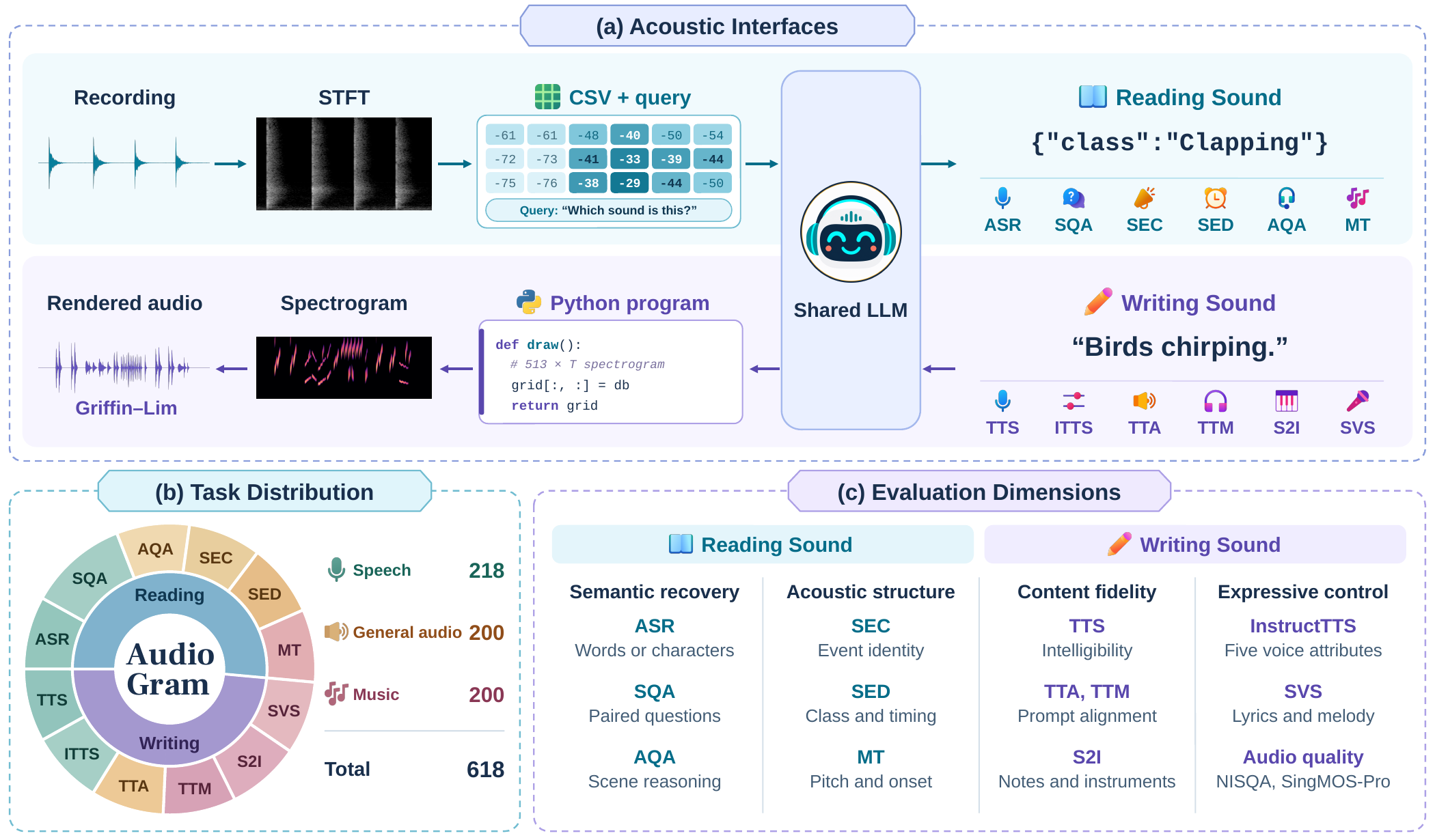}
\caption{\textbf{The design of AudioGram.} (a) LLMs read spectrograms and write executable synthesis programs. (b) The 618 cases span 318 understanding and 300 generation examples. (c) We evaluate understanding against human-verified annotations and assess generation for instruction adherence and perceptual quality.}
\label{fig:interfaces}
\end{figure*}

To test whether LLMs can read and write sound through text, we define a shared spectrogram interface (Sec.~\ref{sec:bench-interfaces}).
To probe these abilities across domains, we design 12 tasks spanning speech, general audio, and music (Sec.~\ref{sec:bench-taxonomy}).
We then present an automated protocol for evaluating model responses and generated audio (Sec.~\ref{sec:bench-metrics}).
Figure~\ref{fig:interfaces} illustrates the overall design of AudioGram.

\subsection{Acoustic Interfaces}
\label{sec:bench-interfaces}

We adopt magnitude spectrograms as a shared acoustic representation because they explicitly capture time--frequency structure across auditory domains and support waveform reconstruction without learned audio codecs.
Under our primary text-only protocol, fixed signal processing bridges waveforms and spectrograms, allowing LLMs to read and write sound through text alone.

\paragraph{Reading Sound.}
Given a recording $x$ and a task query $q$, an LLM $f_\theta$ predicts a structured answer $\hat{y} = f_\theta(\Phi(x), q)$.
The transformation $\Phi$ computes a spectrogram, pools spectral power over time and frequency to reduce the textual sequence length, and serializes the quantized values into a CSV matrix.
The model receives only the numerical matrix, its axis definitions, and the task query, without auxiliary acoustic annotations.

\paragraph{Writing Sound.}
Given a specification $c$, such as a sentence, a sound description, or a musical score, the model generates an executable Python program $p = f_\theta(c)$ that directly constructs a magnitude spectrogram using restricted NumPy operations.
A fixed renderer executes the program and reconstructs the waveform $\hat{x} = \mathcal{R}(p)$ via Griffin--Lim~\citep{griffin1984signal,perraudin2013fast}.

\paragraph{Alternative Interfaces.}
To investigate how acoustic interfaces influence auditory performance, we additionally evaluate spectrogram images and native audio for understanding, and Csound- or MIDI-based synthesis for generation, while keeping the underlying tasks unchanged.
Implementation details are provided in Section~\ref{sec:analysis}.

\subsection{Task Design and Dataset Construction}
\label{sec:bench-taxonomy}

AudioGram comprises 618 test cases across 12 tasks, with 318 recordings for understanding and 300 prompts for generation.
To investigate the relationship between reading and writing sound, we design complementary tasks across speech, general audio, and music.
Within each domain, we vary the information models must recover or reproduce to probe acoustic modeling, semantic recovery, and expressive control.

\paragraph{Understanding Tasks.}
For speech, we test whether models can extract specific information in spoken question answering (SQA)~\citep{bastianelli2020slurp} or transcribe entire utterances in automatic speech recognition (ASR)~\citep{panayotov2015librispeech,bu2017aishell}.
General audio tasks include sound event classification (SEC)~\citep{fonseca2022fsd50k}, sound event detection (SED) for temporal localization~\citep{turpault2019sound}, and acoustic scene question answering (AQA) to assess contextual reasoning~\citep{lipping2022clothoaqa}.
Music transcription (MT) requires models to recover the pitch and timing of notes from musical performances~\citep{li2019urmp}.

\paragraph{Generation Tasks.}
For speech, text-to-speech (TTS)~\citep{koizumi2023librittsr,shi2021aishell3} requires models to synthesize a given utterance, while InstructTTS (ITTS)~\citep{huang2025instructttseval} further introduces constraints on vocal attributes and speaking style.
For general audio, text-to-audio (TTA) prompts range from specifying a sound source to describing an event sequence.
Music generation ranges from composing music from textual descriptions (TTM)~\citep{manco2023songdescriber} to rendering specified scores (S2I) and synthesizing singing voices with prescribed lyrics and melodies (SVS)~\citep{zhang2024gtsinger}.

\paragraph{Data Curation and Quality Control.}
We construct AudioGram from established audio benchmarks, including FSD50K~\citep{fonseca2022fsd50k} and URMP~\citep{li2019urmp}, supplemented with task-specific questions and prompts.
For all 318 understanding cases, human reviewers verify recording clarity and correct inconsistencies in transcripts, reference answers, and temporal annotations.
For the 300 generation cases, we retain only high-quality reference recordings that closely match both the content and acoustic attributes specified in the prompts.
Further details are provided in Appendix~\ref{app:dataset}.

\subsection{Evaluation Protocol}
\label{sec:bench-metrics}

We evaluate each test case independently in a single turn.
All tasks carry equal weight and are scored on a 0--100 scale, with no credit for failed or invalid outputs.

\paragraph{Understanding Evaluation.}
We score model responses against human-verified annotations.
ASR scores are derived from English word error rate (WER) and Mandarin character error rate (CER).
We average recall across classes for SEC and accuracy across question formats for AQA.
For SED and MT, we compute event-level and note-level F1 scores, respectively.
To control for textual cues in SQA, we construct 34 pairs of recordings with identical questions and answer choices but different correct answers.
A pair receives credit only if both responses are correct.

\paragraph{Generation Evaluation.}
We evaluate generated audio along two equally weighted dimensions, \textbf{instruction adherence} and \textbf{perceptual quality}, each contributing up to 50 points.
For instruction adherence, we assess text accuracy and attribute control in speech synthesis, note and instrument accuracy in instrumental rendering, and lyric and pitch accuracy in singing synthesis.
For TTA and TTM, we complement audio--text similarity~\citep{wu2023large,zhu2025muq} with a rubric-based checklist, using AnyAudio-Judge~\citep{li2026anyaudiojudge} to independently assess requirements such as event counts, instrumentation, and musical style.
For perceptual quality, we employ domain-specific evaluators to assess speech naturalness, background noise, and expressiveness~\citep{saeki2022utmos,reddy2022dnsmos,lin2025decoding}.
For general audio and music, we evaluate production quality and perceptual appeal~\citep{tjandra2025aes,deshmukh2024pam}, with an additional assessment of vocal quality for singing synthesis~\citep{tang2026singmos}.
Details are provided in Appendix~\ref{app:scoring}.

\begin{table*}[!tp]
\centering
\caption{Results across twelve tasks. GT denotes Griffin--Lim-reconstructed reference audio for generation. For each task, the best model scores are shown in \textbf{bold} and the second-best scores are \underline{underlined}.}
\label{tab:main-results}
\fontsize{7.5}{8.8}\selectfont
\setlength{\tabcolsep}{2pt}
\renewcommand{\arraystretch}{1.10}
\begin{tabularx}{\textwidth}{@{}l*{6}{Y}@{\hspace{6pt}}*{6}{Y}@{}}
\toprule
 & \multicolumn{6}{c}{\textbf{Generation Tasks}} & \multicolumn{6}{c}{\textbf{Understanding Tasks}}\\
\cmidrule(lr){2-7}\cmidrule(l){8-13}
\textbf{Model} & \textbf{TTS} & \textbf{ITTS} & \textbf{TTA} & \textbf{TTM} & \textbf{S2I} & \textbf{SVS} & \textbf{ASR} & \textbf{SQA} & \textbf{SEC} & \textbf{SED} & \textbf{AQA} & \textbf{MT}\\
\midrule
\textbf{GT} & 79.07 & 71.75 & 74.61 & 68.00 & 68.23 & 75.70 & \pending & \pending & \pending & \pending & \pending & \pending\\
\midrule
\rowcolor{archgray}\multicolumn{13}{l}{\textit{GPT family}}\\
GPT 6.3 Astra & 64.49 & 62.52 & \bestscore{66.07} & \bestscore{61.24} & \bestscore{51.07} & \bestscore{66.14} & \bestscore{34.87} & 73.53 & \bestscore{94.00} & \secondscore{67.88} & 65.39 & \bestscore{84.17}\\
GPT 6.2 Astra & 58.82 & 56.43 & 60.03 & \secondscore{59.21} & 46.17 & \secondscore{59.60} & \secondscore{6.24} & 58.82 & 88.00 & 56.25 & \secondscore{67.47} & \secondscore{82.03}\\
GPT 6.2 Sol & 63.18 & \secondscore{63.46} & 54.09 & 56.05 & \secondscore{47.69} & 58.35 & 3.85 & 55.88 & 75.00 & 39.53 & 57.13 & 72.28\\
GPT 6.1 Terra & 33.79 & 40.13 & 45.67 & 54.68 & 45.35 & 47.24 & 0.00 & 23.53 & 66.83 & 34.97 & 45.99 & 51.60\\
GPT 6 Luna & 19.41 & 28.39 & 43.70 & 50.58 & 36.43 & 38.23 & 0.34 & 17.65 & 33.67 & 23.68 & 38.46 & 14.96\\
\midrule
\rowcolor{archgray}\multicolumn{13}{l}{\textit{Claude family}}\\
Claude Opus 5.5 & 61.95 & 56.11 & 45.30 & 55.67 & 44.63 & 46.71 & 0.00 & 41.18 & 67.83 & 24.41 & \bestscore{69.97} & 67.41\\
Claude Sonnet 5.5 & 38.91 & 45.25 & 41.81 & 52.91 & 34.40 & 38.21 & 0.00 & 8.82 & 11.67 & 20.22 & 28.37 & 34.39\\
Claude Haiku 5.5 & 25.07 & 31.80 & 40.31 & 52.89 & 38.59 & 38.02 & 0.00 & 17.65 & 34.33 & 14.17 & 42.06 & 11.74\\
\midrule
\rowcolor{archgray}\multicolumn{13}{l}{\textit{Gemini family}}\\
Gemini 4 Neon & \secondscore{66.71} & \bestscore{65.52} & 57.24 & 58.09 & 46.72 & 58.35 & 1.37 & \bestscore{82.35} & \secondscore{89.00} & 58.97 & 51.31 & 49.73\\
Gemini 4 Carbon & \bestscore{67.31} & 30.03 & \secondscore{61.14} & 57.16 & 47.28 & 39.98 & 0.99 & \secondscore{79.41} & 84.33 & \bestscore{70.89} & 47.22 & 38.82\\
Gemini 4 Hydrogen & 61.24 & 55.55 & 53.26 & 51.98 & 43.28 & 52.73 & 0.00 & 64.71 & 80.83 & 48.84 & 46.76 & 60.57\\
Gemini 4 Argon & 63.37 & 63.04 & 53.20 & 52.23 & 41.35 & 53.56 & 0.00 & 70.59 & 86.83 & 49.06 & 61.09 & 68.76\\
\midrule
\rowcolor{archgray}\multicolumn{13}{l}{\textit{Additional frontier families}}\\
Grok 4.7 & 34.39 & 41.12 & 45.43 & 55.39 & 39.74 & 41.93 & 1.65 & 29.41 & 55.83 & 24.87 & 49.26 & 60.34\\
GLM 5.4 & 29.52 & 34.09 & 40.04 & 52.22 & 39.30 & 41.68 & 0.00 & 8.82 & 43.33 & 11.39 & 39.69 & 25.51\\
GLM 5.3 Flash & 27.15 & 31.46 & 32.98 & 40.14 & 35.11 & 35.59 & 1.88 & 20.59 & 39.67 & 11.94 & 42.16 & 20.55\\
MiniMax M4 & 43.61 & 50.56 & 41.05 & 44.41 & 33.53 & 38.04 & 0.85 & 35.29 & 67.00 & 21.18 & 37.27 & 24.52\\
Qwen4 Max & 51.01 & 55.77 & 40.91 & 54.01 & 39.52 & 46.68 & 0.80 & 50.00 & 67.00 & 27.32 & 47.82 & 23.28\\
DeepSeek V4.1 Flash & 32.44 & 33.87 & 43.94 & 52.95 & 40.19 & 39.68 & 0.00 & 26.47 & 56.17 & 24.36 & 48.03 & 24.65\\
DeepSeek V4 Pro & 27.62 & 35.81 & 43.11 & 48.74 & 36.64 & 38.64 & 1.97 & 17.65 & 49.50 & 20.65 & 57.94 & 35.36\\
Kimi K3.1 Pro & 41.18 & 38.92 & 40.76 & 44.86 & 41.55 & 40.73 & 0.99 & 38.24 & 52.17 & 24.44 & 51.94 & 29.02\\
Seed 2.1 Pro & 39.07 & 44.09 & 39.87 & 44.90 & 33.66 & 37.91 & 2.75 & 35.29 & 69.00 & 19.38 & 43.65 & 41.15\\
HY4 & 40.52 & 44.35 & 40.33 & 52.37 & 42.17 & 44.20 & 0.30 & 29.41 & 60.00 & 16.67 & 36.03 & 23.01\\
Step 5 & 28.64 & 26.52 & 28.57 & 27.61 & 30.44 & 19.04 & 0.68 & 26.47 & 30.67 & 13.04 & 35.78 & 15.51\\
\bottomrule
\end{tabularx}
\end{table*}

\section{Auditory Check-up of Frontier LLMs}
\label{sec:experiments}

\subsection{Experimental Setup}
\label{sec:exp-setup}

\paragraph{Evaluated Models.}
\hspace{0pt plus 1pt}We evaluate 23 frontier LLMs from 12 model families across all 12 tasks in AudioGram.
To capture both within-family and cross-family variations in auditory capabilities, we include multiple variants of GPT, Claude, and Gemini, alongside representative models from Grok, GLM, MiniMax, Qwen, DeepSeek, Kimi, Seed, HY, and Step.
Even for models with native audio capabilities, we restrict their inputs and outputs to text in the main evaluation, allowing us to probe their auditory capabilities through language and code alone.
We further investigate alternative acoustic interfaces and model scaling in Section~\ref{sec:analysis}.

\paragraph{Implementation Details.}
Where supported, our default settings are \texttt{high} reasoning effort and a maximum response length of 65,536 tokens, including reasoning tokens.
Both understanding and generation use 16\,kHz mono audio with a 1,024-point STFT, a 4\,ms hop, and a dynamic range of $[-80,0]$\,dB.
For understanding, we use a 1,024-sample Hann window and apply mean-power pooling to obtain 64 frequency bands at 40\,ms intervals, followed by integer quantization.
For generation, we use a 400-sample Hann window and retain the full $513 \times T$ spectrogram for waveform reconstruction with 128 Griffin--Lim iterations.

\subsection{Main Results}
\label{sec:exp-main}

\begin{table*}[!t]
\centering
\caption{Component scores for GPT, Gemini, and Claude models under the text-only protocol.
(a) Speech uses English WER and music uses pitch--onset F1.
(b) MT additionally requires matching offsets. SVS measures framewise pitch accuracy and S2I measures target instrument recall.}
\label{tab:auditory-components}
\begingroup
\fontsize{8}{9.3}\selectfont
\setlength{\tabcolsep}{2.5pt}
\renewcommand{\arraystretch}{1.10}
\begin{tabularx}{\textwidth}{@{}l*{4}{Y}@{\hspace{12pt}}*{5}{Y}@{}}
\toprule
&\multicolumn{4}{c}{(a) Reading and writing} &\multicolumn{5}{c}{(b) Acoustic structure and control}\\
\cmidrule(r{6pt}){2-5}\cmidrule(l{6pt}){6-10}
&\multicolumn{2}{c}{Speech (WER $\downarrow$)} &\multicolumn{2}{c}{Music (note F1 $\uparrow$)}
&\multicolumn{2}{c}{Structure $\uparrow$}&\multicolumn{3}{c}{Instruction adherence $\uparrow$}\\
\cmidrule(lr){2-3}\cmidrule(lr){4-5}\cmidrule(lr){6-7}\cmidrule(lr){8-10}
Model&TTS&ASR&S2I&MT&MT&SVS&ITTS&TTA&S2I\\[-1pt]
&\fontsize{7}{8}\selectfont EN WER&\fontsize{7}{8}\selectfont EN WER&\fontsize{7}{8}\selectfont Pitch+on.&\fontsize{7}{8}\selectfont Pitch+on.&\fontsize{7}{8}\selectfont +Offset&\fontsize{7}{8}\selectfont Pitch acc.&\fontsize{7}{8}\selectfont APS /20&\fontsize{7}{8}\selectfont Adh. /50&\fontsize{7}{8}\selectfont Inst. recall\\
\midrule
GPT 6.3 Astra & 4.7 & 51.5 & 58.7 & 84.2 & 80.2 & 90.1 & 16.4 & 37.9 & 36.0 \\
GPT 6.2 Astra & 11.2 & 94.2 & 43.2 & 82.0 & 75.2 & 92.6 & 16.2 & 32.3 & 30.4 \\
GPT 6.2 Sol & 10.7 & 96.3 & 52.4 & 72.3 & 66.1 & 92.1 & 17.8 & 29.2 & 32.7 \\
GPT 6.1 Terra & 58.9 & 107.9 & 34.6 & 51.6 & 44.4 & 89.6 & 14.4 & 20.8 & 32.5 \\
GPT 6 Luna & 97.3 & 99.3 & 34.1 & 15.0 & 10.1 & 88.7 & 10.4 & 20.8 & 16.1 \\
\midrule
Gemini 4 Neon & 6.0 & 100.0 & 46.1 & 49.7 & 49.0 & 91.4 & 17.6 & 30.0 & 27.3 \\
Gemini 4 Carbon & 5.6 & 98.6 & 56.4 & 38.8 & 36.5 & 92.9 & 8.0 & 33.4 & 27.0 \\
Gemini 4 Hydrogen & 9.4 & 102.0 & 43.1 & 60.6 & 56.8 & 92.0 & 16.0 & 24.8 & 25.5 \\
Gemini 4 Argon & 8.5 & 100.0 & 50.0 & 68.8 & 66.3 & 91.8 & 18.0 & 28.1 & 27.6 \\
\midrule
Claude Opus 5.5 & 17.3 & 102.1 & 37.8 & 67.4 & 61.3 & 86.3 & 16.8 & 20.3 & 34.3 \\
Claude Sonnet 5.5 & 28.6 & 146.8 & 31.0 & 34.4 & 28.7 & 84.2 & 14.0 & 18.2 & 18.2 \\
Claude Haiku 5.5 & 66.7 & 204.9 & 21.1 & 11.7 & 6.3 & 86.9 & 11.8 & 18.3 & 21.5 \\
\bottomrule
\end{tabularx}
\endgroup
\end{table*}


\paragraph{Finding 1. GPT~6.3 Astra leads in both generation and understanding.}
As shown in Table~\ref{tab:main-results}, GPT and Gemini models occupy the top seven positions overall and achieve the highest scores on 11 of the 12 tasks.
Among them, GPT~6.3 Astra ranks first overall (65.95), leading in both generation (61.92) and understanding (69.97).
Its advantage is particularly pronounced in understanding, where it outperforms GPT~6.2 Astra by 10.17 points, compared with a 3.15-point lead over Gemini~4 Neon in generation.
GPT~6.3 Astra also demonstrates consistently strong performance across diverse understanding tasks, being the only model to rank among the top three on all six.

\paragraph{Finding 2. The relationship between reading and writing sound varies across domains.}
We take GPT, Gemini, and Claude, three of the leading model families on AudioGram, as examples.
For \textbf{speech}, these models exhibit a pronounced advantage in synthesis over transcription.
An external recognizer achieves an average English WER of 27.1\% on their valid TTS outputs, whereas all models except GPT~6.3 Astra exhibit WERs above 94\% on ASR.
Even for GPT~6.3 Astra, its ASR WER of 51.5\% far exceeds the 4.7\% measured on its synthesized speech, as shown in Table~\ref{tab:auditory-components}a.
For \textbf{music}, the opposite trend emerges.
Pitch--onset F1 averages 53.0\% for music transcription and 42.4\% for score-to-instrument synthesis, suggesting that models recover pitch and timing more easily than they reproduce them from scores.
For \textbf{general audio}, models that perform better at sound generation also tend to excel at recognizing and locating sound events.
Across all 23 models in Table~\ref{tab:main-results}, Pearson's $r$ reaches 0.79 between TTA and SEC and 0.94 between TTA and SED.

\paragraph{Finding 3. Acoustic modeling is a shared strength, semantic recovery remains a bottleneck, and expressive control sets models apart.}
\textbf{Acoustic modeling} is a shared strength.
In singing synthesis, 22 of 23 models exceed 80\% framewise pitch accuracy on valid outputs.
Yet accurate pitch reproduction does not guarantee intelligible lyrics.
Gemini~4 Neon and GPT~6 Luna achieve similar pitch accuracies (91.4\% and 88.7\%), but their English lyric CERs are 2.1\% and 95.1\%, respectively.
On SQA, 11 of 23 models score below 30\%, near or below the 25\% chance level.
Together with ASR scores below 5 for 21 models, these results suggest that \textbf{semantic recovery} remains challenging (Table~\ref{tab:main-results}).
\textbf{Expressive control} varies even among models with similar expressiveness scores.
On ITTS, all three Claude models achieve nearly identical DeEAR scores, but their attribute adherence scores range from 11.8 to 16.8 out of 20 (Appendix~\ref{app:components}).
This gap highlights the challenge of translating natural language instructions into precise acoustic adjustments.

\section{Analysis}
\label{sec:analysis}

The preceding results reveal uneven capabilities in reading and writing sound through text.
To better understand what shapes these capabilities, we investigate synthesis interfaces (Section~\ref{sec:exp-renderers}), input modalities (Section~\ref{sec:exp-csv-png}), and model scaling within the Qwen3 family (Section~\ref{sec:exp-scaling}).

\subsection{Synthesis Interfaces}
\label{sec:exp-renderers}

\begin{table*}[!t]
\centering
\caption{Renderer comparison for six models. The second row of each pair uses Csound for TTS and TTA and MIDI for TTM. (a) Scores cover all 50 prompts. (b) TTS metrics cover rendered speech, with Mandarin CER and English WER in percent.}
\label{tab:renderers}
\begingroup
\fontsize{8}{9.4}\selectfont
\setlength{\tabcolsep}{3pt}
\renewcommand{\arraystretch}{1.14}
\begin{tabularx}{\textwidth}{@{}llYYY@{\hspace{12pt}}cYYc}
\toprule
& & \multicolumn{3}{c}{(a) Generation scores} & \multicolumn{4}{c}{(b) TTS metrics}\\
\cmidrule(r{6pt}){3-5}\cmidrule(l{6pt}){6-9}
Model & Renderer & TTS$\uparrow$ & TTA$\uparrow$ & TTM$\uparrow$ & CER / WER$\downarrow$ & BAK$\uparrow$ & NISQA$\uparrow$ & UTMOSv2$\uparrow$\\
\midrule
\multirow{2}{*}{GPT 6.3 Astra} & Spectrogram & 64.49 & 66.07 & 61.24 & 7.2 / 4.7 & 3.95 & 2.05 & 1.34\\
 & Csound / MIDI & 57.86 & 66.94 & 69.94 & 46.5 / 32.5 & 4.14 & 2.89 & 1.59\\
\midrule
\multirow{2}{*}{Claude Opus 5.5} & Spectrogram & 61.95 & 45.30 & 55.67 & 20.7 / 17.3 & 3.96 & 1.82 & 1.05\\
 & Csound / MIDI & 41.69 & 51.78 & 67.41 & 71.2 / 51.0 & 3.96 & 2.25 & 1.27\\
\midrule
\multirow{2}{*}{Gemini 4 Neon} & Spectrogram & 66.71 & 57.24 & 58.09 & 14.4 / 6.0 & 3.98 & 1.85 & 1.09\\
 & Csound / MIDI & 60.15 & 62.66 & 70.60 & 40.8 / 26.4 & 4.11 & 2.89 & 1.65\\
\midrule
\multirow{2}{*}{DeepSeek V4.1 Flash} & Spectrogram & 32.44 & 43.94 & 52.95 & 74.2 / 64.0 & 3.39 & 1.39 & 0.66\\
 & Csound / MIDI & 33.06 & 54.14 & 62.31 & 88.6 / 288.3 & 3.74 & 2.06 & 1.24\\
\midrule
\multirow{2}{*}{Kimi K3.1 Pro} & Spectrogram & 41.18 & 40.76 & 44.86 & 60.6 / 33.0 & 3.75 & 1.42 & 0.71\\
 & Csound / MIDI & 34.86 & 53.78 & 63.04 & 87.6 / 67.0 & 3.92 & 2.46 & 1.17\\
\midrule
\multirow{2}{*}{Grok 4.7} & Spectrogram & 34.39 & 45.43 & 55.39 & 79.3 / 56.3 & 3.46 & 1.74 & 0.87\\
 & Csound / MIDI & 37.67 & 53.56 & 68.43 & 78.6 / 290.9 & 3.99 & 2.58 & 1.25\\
\bottomrule
\end{tabularx}
\endgroup
\end{table*}

Can LLMs generate higher-quality audio by delegating the construction of fine-grained acoustic details to structured renderers?
Inspired by code-based visual and 3D generation, we introduce alternative synthesis interfaces while keeping the underlying tasks and generation targets unchanged.
For speech and sound effects, models specify synthesis events in Csound\footnote{\url{https://csound.com/}}.
For music, they generate MIDI sequences rendered by FluidSynth\footnote{\url{https://www.fluidsynth.org/}}.
Table~\ref{tab:renderers} presents results for six representative models, with the full comparison provided in Appendix~\ref{app:renderers}.

\paragraph{Structured renderers improve perceptual quality.}
Across the six models in Table~\ref{tab:renderers}, Csound improves the perceptual quality score on TTA by approximately 8.4 points on average.
For TTS, all 23 models achieve higher NISQA and UTMOSv2 scores with Csound.
These improvements may stem from the synthesis priors embedded in structured renderers, which reduce the need to construct detailed time--frequency patterns from scratch.
For instance, MIDI synthesis yields a substantially larger gain on S2I than on TTM (32.36 vs.\ 8.28 points), as the former already provides note sequences and leaves timbre synthesis to the renderer.

\paragraph{Gains in perceptual quality can come at the expense of content fidelity.}
Despite these gains, five of the six models exhibit lower instruction adherence on TTA with Csound.
This trade-off is particularly pronounced in speech synthesis, where English WER increases for 21 of 22 models with paired measurements.
For GPT~6.3 Astra, NISQA rises from 2.05 to 2.89, while English WER increases from 4.7\% to 32.5\% (Table~\ref{tab:renderers}b).
While synthesis priors simplify acoustic modeling, the constraints imposed by structured renderers may limit the fine-grained acoustic control required to faithfully reproduce linguistic content.

\subsection{Input Modalities}
\label{sec:exp-csv-png}

\DeclareRobustCommand{\iconText}{\tikz[baseline=-0.6ex,x=0.1em,y=0.1em]{%
  \draw[line width=0.5pt,fill=white] (0,-5) rectangle (8,6); \foreach \y in {3.3,1.3,-0.7,-2.7}{\draw[line width=0.5pt] (1.6,\y)--(6.4,\y);}}}
\DeclareRobustCommand{\iconImage}{\tikz[baseline=-0.6ex,x=0.1em,y=0.1em]{%
  \draw[line width=0.5pt,fill=white] (0,-5) rectangle (11,6); \fill (2.8,3.2) circle (1.1);
  \fill (1,-4) -- (4.5,0.5) -- (6.5,-1.5) -- (8,0) -- (10,-4) -- cycle;}}
\DeclareRobustCommand{\iconAudio}{\tikz[baseline=-0.6ex,x=0.1em,y=0.1em]{%
  \fill (0,-2) rectangle (2.5,2) (2.5,-2) -- (6,-5) -- (6,5) -- (2.5,2) -- cycle;
  \draw[line width=0.5pt] (7.4,-2.4) arc (-40:40:3.6); \draw[line width=0.5pt] (9.2,-4) arc (-40:40:5.6);}}
\begin{table*}[t]
\centering
\caption{Understanding scores by input modality. The best score for each model and task is in \textbf{bold}.}
\label{tab:omni-modality}
\begingroup
\fontsize{9.5}{11}\selectfont
\setlength{\tabcolsep}{3.5pt}
\renewcommand{\arraystretch}{1.10}
\newcommand{\inputType}[2]{\makebox[1.4em][c]{#1}\hspace{0.35em}#2}
\begin{tabularx}{\textwidth}{@{}ll*{6}{Y}@{}}
\toprule
\multirow{2}{*}{Model} & \multirow{2}{*}{Input modality} &
\multicolumn{2}{c}{Speech} & \multicolumn{3}{c}{General audio} & \multicolumn{1}{c@{}}{Music}\\
\cmidrule(lr){3-4}\cmidrule(lr){5-7}\cmidrule(l){8-8}
 & & ASR & SQA & SEC & SED & AQA & MT \\
\midrule
\multirow{3}{*}{GPT 6.3 Astra}
 & \inputType{\iconText}{CSV text} & 34.87 & 73.53 & \textbf{94.00} & \textbf{67.88} & 65.39 & \textbf{84.17} \\
 & \inputType{\iconImage}{PNG image} & 5.60 & 61.76 & 84.17 & 59.49 & 63.77 & 80.25 \\
 & \inputType{\iconAudio}{Native audio} & \textbf{98.31} & \textbf{100.00} & 93.00 & 67.43 & \textbf{95.45} & 8.80 \\
\midrule
\multirow{3}{*}{Qwen3.8 Omni Flash}
 & \inputType{\iconText}{CSV text} & 1.35 & 17.65 & 47.33 & 19.48 & 33.70 & \textbf{39.83} \\
 & \inputType{\iconImage}{PNG image} & 0.15 & 8.82 & 46.67 & 12.42 & 49.57 & 2.93 \\
 & \inputType{\iconAudio}{Native audio} & \textbf{98.31} & \textbf{97.06} & \textbf{100.00} & \textbf{53.25} & \textbf{89.58} & 14.20 \\
\midrule
\multirow{3}{*}{Gemini 4 Neon}
 & \inputType{\iconText}{CSV text} & 1.37 & 82.35 & 89.00 & \textbf{58.97} & 51.31 & \textbf{49.73} \\
 & \inputType{\iconImage}{PNG image} & 2.77 & 64.71 & 83.17 & 44.32 & 54.84 & 35.27 \\
 & \inputType{\iconAudio}{Native audio} & \textbf{97.99} & \textbf{97.06} & \textbf{92.50} & 31.71 & \textbf{94.21} & 18.39 \\
\midrule
\multirow{3}{*}{Seed 2.1 Lite}
 & \inputType{\iconText}{CSV text} & 1.94 & 17.65 & 39.83 & 12.94 & 39.90 & \textbf{27.89} \\
 & \inputType{\iconImage}{PNG image} & 1.59 & 23.53 & 36.50 & 6.90 & 2.47 & 6.49 \\
 & \inputType{\iconAudio}{Native audio} & \textbf{98.18} & \textbf{91.18} & \textbf{93.00} & \textbf{28.93} & \textbf{88.35} & 3.58 \\
\bottomrule
\end{tabularx}
\endgroup
\end{table*}

Can richer acoustic representations improve auditory understanding in multimodal LLMs?
Alongside pooled and quantized spectrograms in CSV text, we test full-resolution grayscale PNG spectrograms and native audio from the same recordings.
We evaluate four models that support all three modalities, testing each input separately across the six understanding tasks. Table~\ref{tab:omni-modality} reports the three-way comparison. Appendix~\ref{app:inputs} compares CSV and PNG across a broader set of models.

\paragraph{Higher spectral resolution does not guarantee better auditory understanding.}
Full-resolution PNG spectrograms contain roughly $80\times$ as many time--frequency bins as the pooled CSV matrices.
Yet across the four Omni-LLMs, CSV yields higher mean scores on all six tasks and wins 20 of 24 model--task comparisons.
The largest gap occurs in music transcription, where all four models perform better with CSV by an average of 19.17 points.
One possible explanation is that numerical representations give models direct access to spectral intensities and their corresponding time and frequency coordinates, whereas visual encoding may obscure these fine-grained correspondences.
These results suggest that the benefit of finer spectral detail depends on how effectively models can access and interpret it.

\paragraph{Native audio favors semantic understanding but can compromise acoustic precision.}
All four models score highest on ASR, SQA, and AQA with native audio, possibly because dedicated audio encoders help extract linguistic and contextual information.
For music transcription, however, all four perform best with CSV.
Switching from CSV to native audio raises GPT~6.3 Astra's ASR score from 34.87 to 98.31 but lowers its pitch--onset F1 from 84.17\% to 8.80\%.
Even with the onset tolerance relaxed to 200\,ms for native audio, all four models still achieve higher F1 with CSV at the original 50\,ms tolerance.
One possible explanation is that learned audio representations prioritize semantic abstraction at the expense of fine-grained spectral and temporal cues.
Preserving acoustic precision alongside semantic understanding remains a challenge for Omni-LLMs.

\subsection{Model Scaling within Qwen3}
\label{sec:exp-scaling}

\begin{figure}[htbp]
\centering
\includegraphics[width=\columnwidth]{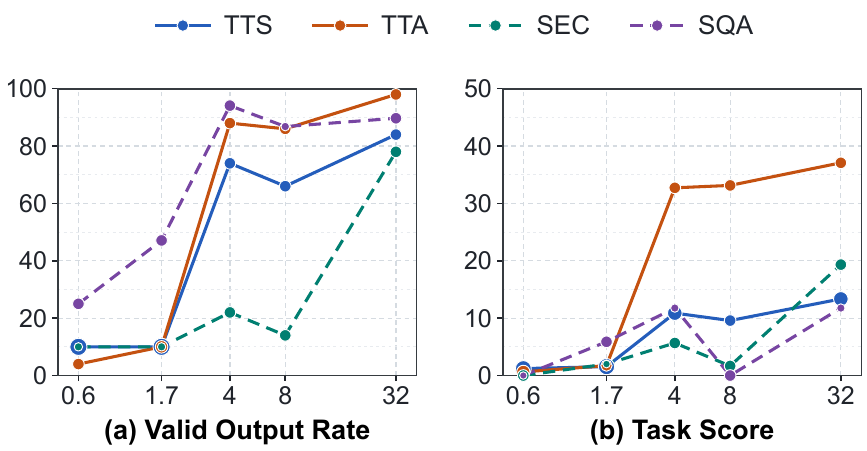}
\caption{Qwen3 scaling across four tasks.}
\label{fig:qwen-scaling}
\end{figure}

At what scale do LLMs begin to read and write sound, and how does this vary across tasks?
To investigate this question, we evaluate five dense Qwen3 models ranging from 0.6B to 32B parameters on two speech tasks (TTS and SQA) and two general audio tasks (TTA and SEC) under the text-only protocol.
All models use thinking mode with output budgets of 16K tokens for generation and 8K for understanding.
Detailed results are provided in Appendix~\ref{app:scaling}.

\paragraph{Output validity can improve well before task performance.}
As shown in Figure~\ref{fig:qwen-scaling}(a), from 1.7B to 4B, rendering success rates rise from 10\% on both generation tasks to 74\% for TTS and 88\% for TTA.
On SQA, the proportion of correctly formatted answers doubles from 47.1\% to 94.1\%, yet the 4B model correctly answers both items in only four of 34 pairs.
SEC remains an exception, with only 22\% valid responses at 4B.
These results suggest that models as small as 4B may already possess sufficient programming and instruction-following capabilities to support further specialization in audio synthesis.

\paragraph{Scaling improves perceptual quality more readily than content fidelity.}
As shown in Figure~\ref{fig:qwen-scaling}(b), TTA scores rise sharply from 1.73 at 1.7B to 32.72 at 4B, reaching 37.08 at 32B.
From 4B to 32B, improvements in perceptual quality account for approximately 92\% and 89\% of the score gains on TTA and TTS, respectively.
In contrast, scaling brings little improvement in the ability to reproduce spoken content, with TTS text correctness rising from just 0.20 to 0.48 out of 50 points.
A similar pattern emerges in speech understanding, where paired SQA accuracy is 11.76\% at both 4B and 32B, well below the 25\% chance level.
Developing reliable speech understanding and generation may require richer acoustic knowledge and stronger language modeling to align fine-grained acoustic patterns with linguistic units.

\section{Conclusion}

We introduce \textbf{AudioGram}, a cross-domain benchmark for investigating whether LLMs can read and write sound through a text-only interface.
Our evaluation of 23 frontier LLMs reveals emerging capabilities in both directions, with pronounced asymmetries across domains.
Most models perform better at speech synthesis than at speech transcription, while the opposite trend emerges in music.
For general audio, understanding and generation are strongly correlated.
Beyond these domain-specific patterns, LLMs exhibit promising acoustic modeling capabilities but struggle with semantic recovery, while expressive control varies considerably across models.
Our analyses further demonstrate that auditory performance depends on both model scale and the acoustic interfaces employed.
We hope AudioGram and our empirical findings can guide future research toward more general and balanced auditory intelligence in LLMs.

\section*{Limitations}
First, AudioGram focuses on short audio clips, leaving the performance of LLMs on longer recordings largely unexplored.
Second, our exploration of text-based acoustic interfaces remains preliminary.
Reading requires interpreting quantized spectrograms, whereas writing involves generating executable programs.
These differences in representation and task formulation may confound direct comparisons between auditory understanding and generation.
Finally, although previous studies have demonstrated substantial agreement between automatic evaluation metrics and human judgments~\citep{saeki2022utmos,li2026anyaudiojudge}, their reliability may vary for audio synthesized from LLM-generated programs.
Future work could incorporate human listening tests to further validate our evaluation protocol.

\bibliography{references_audio}
\appendix
\twocolumn[{\captionsetup{hypcap=false}
\captionof{table}{Sources and targets of all 618 cases. Generation counts refer to reference recordings.}
\label{tab:inventory}
\begingroup
\fontsize{8.2}{9.2}\selectfont
\setlength{\tabcolsep}{3pt}
\begin{tabularx}{\linewidth}{@{}llrXl@{}}
\toprule
\textbf{Domain} & \textbf{Task} & \textbf{Cases} & \textbf{Source and composition} & \textbf{Target}\\
\midrule
\multicolumn{5}{@{}l}{\emph{Understanding (318 recordings)}}\\
Speech & ASR & 50 & LibriSpeech (28) + AISHELL-1 (22) & Full transcript\\
 & SQA & 68 & SLURP-real (68) & One of two choices\\
General audio & SEC & 50 & FSD50K (50) & Event label\\
 & SED & 50 & DESED (50) & Labels and event boundaries\\
 & AQA & 50 & Clotho-AQA (43) + Kokoro (7) & Short answer or option letter\\
Music & MT & 50 & URMP (50) & Note pitches, times, and voices\\
\midrule
\multicolumn{5}{@{}l}{\emph{Generation (300 prompts)}}\\
Speech & TTS & 50 & LibriTTS-R (20) + AISHELL-3 (20) + Fish Audio Drama 3 (10) & Spoken sentence\\
 & ITTS & 50 & InstructTTSEval (40) + SeedAudio (10) & Attribute-controlled speech\\
General audio & TTA & 50 & FSD50K (40) + SeedAudio (10) & Described sound events\\
Music & TTM & 50 & Song Describer (40) + YuE2-3B (10) & Instrumental music\\
 & S2I & 50 & URMP (40) + SeedAudio (10) & Performance of the given score\\
 & SVS & 50 & GTSinger (40) + ACE-KiSing (5) + M4Singer (5) & Unaccompanied singing\\
\bottomrule
\end{tabularx}
\par\endgroup
\vspace{\dbltextfloatsep}}]

\section{Dataset Construction}
\label{app:dataset}

\subsection{Acoustic Interface Specifications}
\label{app:interfaces}

\paragraph{Spectrogram generation.}
The model returns Python code defining \texttt{draw()} with no arguments. Using restricted NumPy operations, the function returns a $513\times T$ array of finite floating-point values $D\in[-80,0]$\,dB.
A 1,024-point STFT at 16\,kHz uses a 400-sample Hann window and a 64-sample hop. Rows span 0--8\,kHz in 15.625\,Hz steps, and columns are 4\,ms apart.
TTS and ITTS allow 200--1,500 frames. For a prescribed duration of $d$ seconds, we fix $T=\mathrm{round}(250d)+1$.
We initialize phase uniformly on $[0,2\pi)$ with seed 0 and run 128 iterations of fast Griffin--Lim with momentum 0.99~\citep{griffin1984signal,perraudin2013fast}.
Each iteration applies an inverse and a forward STFT to update the phase, then restores the target magnitude $10^{D/20}$.
We scale the final waveform by the magnitude reference of 100 and a fixed gain of 0.25, then clip it to $[-0.999,0.999]$ and save it as mono 16-bit PCM.

\paragraph{Spectrogram encoding.}
For understanding, we center a 1,024-sample Hann window every 64 samples on the 16\,kHz mono waveform and zero-pad both ends.
We compute one-sided STFT power relative to a full-scale sinusoid and average it over blocks of eight frequency bins and ten frames.
The last band includes the Nyquist bin, and the final block uses the remaining frames.
We convert mean power $P$ to $10\log_{10}\max(P,10^{-8})$\,dB, clip to $[-80,0]$, and round to the nearest integer.
The headerless CSV has 64 rows in ascending frequency order. Each row lists successive 40\,ms blocks for one 125\,Hz band.

\begin{figure*}[!t]
\newcommand{\promptfield}[1]{\textcolor{green!50!gray!40!black}{\texttt{<#1>}}}
\tcbset{audiogram prompt/.style={
  colback=white,colframe=green!50!gray!40!black,coltitle=white,
  width=\linewidth,arc=1mm,boxrule=0.5mm,
  left=4pt,right=4pt,top=2pt,bottom=2pt,boxsep=2pt,
  fonttitle=\normalsize,fontupper=\fontsize{9.2}{10.5}\selectfont,
  before skip=0pt,after skip=0pt}}
\begin{tcolorbox}[audiogram prompt,title={(a) Generation prompt}]
Return only Python source defining \texttt{draw()} with no arguments. The evaluator supplies numpy as \texttt{np}.\par
Use a linear STFT magnitude spectrogram at 16 kHz, \texttt{N\_FFT=1024}, a 25 ms (400-sample) Hann window, and a 4 ms (64-sample) hop. Frequency bin \texttt{k} is \texttt{k * 16000 / 1024} Hz (15.625 Hz spacing).\par
Return a finite floating-point array of shape \texttt{(513, T)}, with \promptfield{min}--\promptfield{max} frames and values in $[-80,0]$ dB. Use \texttt{20 * log10(magnitude / 100)} for the unnormalized STFT magnitude. Do not peak-normalize individual clips. Use $-80$ dB for silence.\par
Draw the spectrogram directly. Use no imports, files, data, audio waveform construction, FFT, STFT, external models, TTS, ASR, or random state. Ordinary numeric arithmetic, arrays, loops and helper functions are allowed. Use math through numpy.\par
A fixed blind Griffin--Lim reconstruction will convert the drawn magnitudes to audio. Leave some leading and trailing silence. Do not include an explanation.\par\smallskip
\promptfield{task instructions}\par
\promptfield{case inputs}
\end{tcolorbox}
\medskip
\begin{tcolorbox}[audiogram prompt,title={(b) Understanding prompt}]
The recording is encoded as a numeric spectrogram. Each line is one frequency band, ordered from low to high frequency. Comma-separated integers along the line give levels in dB for successive time blocks from the start of the recording.\par\smallskip
The clip was sampled as 16,000 mono samples per second. A short-time Fourier transform uses a 1,024-sample Hann window centered every 64 samples (4 ms), with zero padding at the clip edges. Each window measures energy at 513 nonnegative frequencies from 0 to 8,000 Hz. The level is relative to a full-scale sinusoid. A 10 dB increase means ten times as much power before clipping. Values at $-80$ dB are at the display floor. 0 dB is the reference level.\par\smallskip
Each encoded cell averages power over eight adjacent FFT bins and ten successive STFT frames before conversion to dB, clipping to $[-80,0]$, and rounding to an integer. The last frequency band also includes 8,000 Hz, and the last time block uses all remaining frames. Read \texttt{matrix[r][c]} as energy in frequency band \texttt{r}, starting at \texttt{125*r} Hz, over the block starting at \texttt{0.040*c} seconds. For example, \texttt{matrix[4][25]} covers approximately 500--625 Hz at 1.000--1.040 s.\par
Frequency starts at 0 Hz with a 125.0 Hz step. Time starts at 0 s with a 0.04 s step. Levels range from $-80$ to 0 dB. Clip duration: \promptfield{duration} s.\par\smallskip
\promptfield{CSV matrix}\par
\promptfield{task query and instructions}\par
Response shape: \promptfield{JSON schema}
\end{tcolorbox}
\caption{Shared user prompts for the text-only protocol. Angle brackets mark fields filled in for each case.}
\label{fig:interface-prompts}
\end{figure*}

\paragraph{Generation prompt.}
All six generation tasks share the spectrogram specification in Figure~\ref{fig:interface-prompts}(a).
We adapt the task instructions, generation constraints, and input fields to each task while retaining the same acoustic representation and reconstruction procedure.

\paragraph{Understanding prompt.}
We insert the duration and CSV in Figure~\ref{fig:interface-prompts}(b), followed by the query and response schema. The model returns a single JSON object.

\subsection{Task Formulation}
\label{app:tasks}
All 12 tasks use the interfaces in Appendix~\ref{app:interfaces}. Table~\ref{tab:inventory} summarizes their sources and targets.
TTS, ITTS, and SVS each include 25 English and 25 Mandarin prompts.

\paragraph{ASR.}
Given the language, the model transcribes an English utterance from LibriSpeech~\citep{panayotov2015librispeech} or a Mandarin utterance from AISHELL-1~\citep{bu2017aishell}.

\paragraph{SQA.}
The model answers a two-choice question about time, location, object, or action for each SLURP request~\citep{bastianelli2020slurp}. Within each of 34 pairs, the question and options stay fixed but the correct answer changes.

\paragraph{SEC.}
The model selects one of ten labels for the dominant sound in each FSD50K clip~\citep{fonseca2022fsd50k}.

\paragraph{SED.}
The model reports each target event's label, onset, and offset in four-second DESED clips~\citep{turpault2019sound}.
We include 29 single-event clips, 13 with overlap, three with repetition, and five with no target event.

\paragraph{AQA.}
The model answers 27 yes/no and 16 one-word questions from Clotho-AQA~\citep{lipping2022clothoaqa} and seven spoken three-choice questions synthesized with Kokoro~\citep{hexgrad2025kokoro}.

\paragraph{MT.}
For 25 solo and 25 two-part URMP excerpts~\citep{li2019urmp}, the model transcribes each note's MIDI pitch, onset, offset, and part.

\paragraph{TTS.}
The model synthesizes a given sentence.
We use LibriTTS-R~\citep{koizumi2023librittsr}, AISHELL-3~\citep{shi2021aishell3}, and speech synthesized with Fish Audio Drama~3~\citep{han2026drama}.

\paragraph{ITTS.}
The model synthesizes a sentence with the specified voice, rate, loudness, pitch, or reverberation.
We supplement InstructTTSEval~\citep{huang2025instructttseval} with ten references synthesized by SeedAudio~1.0~\citep{seed2026audio} for adapted prompts.

\paragraph{TTA.}
The model synthesizes the described events, respecting any specified counts and order.
References come from FSD50K~\citep{fonseca2022fsd50k} and SeedAudio.

\paragraph{TTM.}
The model generates ten seconds of instrumental music from text.
We use Song Describer recordings~\citep{manco2023songdescriber} and music generated by YuE2-3B~\citep{yuan2026yue2}.

\paragraph{S2I.}
Given each note's instrument, MIDI pitch, and timing, the model synthesizes all parts together.
We use 25 solo scores and 25 scores for two to five parts from URMP~\citep{li2019urmp} and transcriptions of SeedAudio performances.

\paragraph{SVS.}
Given lyrics, a timed melody, and a target voice, the model synthesizes unaccompanied singing.
We use GTSinger~\citep{zhang2024gtsinger}, ACE-KiSing~\citep{shi2024ace}, and M4Singer~\citep{zhang2022m4singer}.

\subsection{Quality Control}
\label{app:quality-control}
Three undergraduate reviewers assessed all 618 cases for audio quality and annotation accuracy.
For each of the 318 understanding cases, they checked recording clarity and verified transcripts, reference answers, and event or note boundaries against the audio, correcting any discrepancies.
For the 300 generation cases, they retained only high-quality reference recordings that matched both the content and acoustic attributes specified in each prompt.

\begin{table*}[!t]
\centering
\captionsetup{skip=4pt}
\caption{Generation score components. Parentheses give the maximum points per component.}
\label{tab:gen-metrics}
\begingroup
\fontsize{7.8}{8.1}\selectfont
\renewcommand{\arraystretch}{1.00}\setlength{\tabcolsep}{3.5pt}
\begin{tabularx}{\linewidth}{@{}lXl@{}}
\toprule
\textbf{Task} & \textbf{Instruction adherence (50)} & \textbf{Perceptual quality (50)}\\
\midrule
TTS & Text accuracy (50) & BAK (15), NISQA (15), UTMOSv2 (20)\\
ITTS & Text accuracy (30), attribute control (20) & BAK (10), NISQA (10), UTMOSv2 (15), DeEAR (15)\\
TTA & CLAP (15), event checklist (35) & Audiobox PQ (30), PAM (20)\\
TTM & MuQ-MuLan (20), absence of vocals (5), instruments (15), style (10) & Audiobox PQ (30), Audiobox CE (20)\\
S2I & Strict note F1 (20), pitch--onset F1 (15), instrument recall (15) & Audiobox PQ (30), Audiobox CE (20)\\
SVS & Lyric accuracy (20), pitch accuracy (20), vocal attribute (10) & Audiobox CE (25), SingMOS-Pro (25)\\
\bottomrule
\end{tabularx}
\par\endgroup
\end{table*}

\begingroup
\linespread{0.95}\selectfont
\section{Evaluation Protocol}
\label{app:scoring}

\subsection{Understanding Evaluation}
\label{app:understanding-eval}

We treat invalid outputs as empty ASR transcripts, empty SED or MT lists, and incorrect answers for all other tasks.

\paragraph{Speech Transcription.}
We compute English WER and Mandarin CER at the corpus level.\footnote{We divide total edits by the number of reference words or characters in each language (\href{https://www.nist.gov/system/files/documents/2021/08/31/OpenASR21_EvalPlan_v1_3_1.pdf}{NIST}).}
The ASR score is \mbox{$50[c(\mathrm{WER})+c(\mathrm{CER})]$}, with \mbox{$c(e)=\max(0,1-e)$} for fractional error rates $e$.

\paragraph{Paired Speech Question Answering.}
The SQA score is the percentage of pairs with both answers correct.
A fixed choice earns zero. Independent uniform guesses average 25\%.
With CSV input, Seed~2.1 Pro and Claude Haiku~5.5 both answer 38/68 items correctly but solve 12/34 and 6/34 pairs, respectively.
Thus, identical item-level accuracy can mask differences in how reliably models adjust their answers when the spoken content changes.

\paragraph{Classification and Acoustic QA.}
SEC averages recall over ten classes. AQA averages exact-match accuracy across yes/no, one-word, and spoken multiple-choice questions.

\paragraph{Event and Note Matching.}
SED and MT use one-to-one matching per clip and micro F1 across clips.\footnote{Timing tolerances follow \href{https://dcase.community/challenge2020/task-sound-event-detection-and-separation-in-domestic-environments}{DCASE 2020 Task 4} for events and \href{https://mir-eval.readthedocs.io/latest/api/transcription.html}{mir\_eval} for notes.}
SED requires the correct class and onset within 200\,ms. Repetitions count separately. Detections on clips without targets are false positives. MT requires exact MIDI pitch and onset within 50\,ms, ignoring part labels.
SED and the additional MT metric in Table~\ref{tab:auditory-components}b also check offsets. The tolerance is the larger of the onset tolerance and 20\% of the reference duration.

\subsection{Generation Evaluation}
\label{app:generation-eval}

We evaluate generated waveforms along two complementary dimensions, instruction adherence and perceptual quality, each contributing 50 points.
Table~\ref{tab:gen-metrics} summarizes the task-specific metrics and their weights.
We detail the assessment of instruction adherence below and describe score normalization and aggregation in Appendix~\ref{app:normalization}.

\paragraph{Speech Synthesis and Control.}
For TTS and ITTS, we measure text accuracy using the utterance-level correctness $c(e)$ defined in Appendix~\ref{app:understanding-eval}.
We obtain English WER with Whisper large-v3~\citep{radford2023robust} and Mandarin CER with Paraformer-zh~\citep{gao2022paraformer}.
ITTS further evaluates control over five acoustic attributes, with five cases per attribute in each language.
We assess voice characteristics using ECAPA-TDNN, speaking rate through syllable counts per second, loudness through integrated loudness or relative gain, and pitch using SwiftF0~\citep{nieradzik2025swiftf0}.
For each instruction, predefined thresholds determine full, partial, or no compliance, corresponding to 20, 10, and 0 points.
Seed~2.1 Lite evaluates reverberation and cases with insufficient acoustic evidence using the same three-level rubric.\footnote{We use \href{https://huggingface.co/JaesungHuh/voice-gender-classifier}{Huh's ECAPA-TDNN classifier}, \href{https://github.com/csteinmetz1/pyloudnorm}{pyloudnorm} for loudness, and the Lite variant of the \href{https://seed.bytedance.com/en/blog/seed2-1-officially-released-advancing-ai-productivity}{Seed 2.1 family}.}

\paragraph{Text-Conditioned Audio and Music Generation.}
For TTA and TTM, we measure global audio--text alignment using CLAP~\citep{wu2023large} and MuQ-MuLan~\citep{zhu2025muq}, respectively.
We complement these similarity scores with prompt-specific checklists that assess individual requirements, including event counts, temporal ordering, instrumentation, and musical style.
Appendix~\ref{app:rubric} details the rubric-based judging procedure.

\paragraph{Instrumental Performance.}
For S2I, we transcribe synthesized performances using YourMT3+~\citep{chang2024yourmt3+} and match the resulting notes against the input score.
We compute pitch--onset F1 using the same matching criteria as MT in Appendix~\ref{app:understanding-eval}.
Strict note F1 additionally requires matching instruments and note offsets.
Instrument recall measures the proportion of requested instrument types detected in the synthesized audio.

\begingroup
\interlinepenalty=10000\relax
\paragraph{Singing Voice Synthesis.}
For SVS, we independently evaluate lyric accuracy, pitch accuracy, and vocal attributes.
We compute lyric CER from Whisper large-v3 transcriptions in both languages.
Using ROSVOT~\citep{li2024robust}, we compare predicted and reference pitches at 10\,ms intervals over all frames containing target notes.
Missing notes and octave errors count as incorrect.
We use Essentia's pretrained voice classifier to assess compliance with the requested vocal attribute.\footnote{We use Essentia's \href{https://essentia.upf.edu/models/classification-heads/gender/gender-discogs-effnet-1.json}{Discogs-EffNet voice classifier}.}
\par\endgroup

\subsection{Rubric-Based Judging}
\label{app:rubric}

A single audio--text similarity score does not reveal which requirements of a prompt the generated audio satisfies.
We therefore decompose the 100 TTA and TTM prompts into 212 weighted yes/no questions (Table~\ref{tab:rubric-examples}).

\paragraph{Checklist Construction.}
Each of the 50 TTA prompts includes a check for the target sound source.
Nine prompts include one or two additional checks on event counts, timing, or acoustic details, yielding 62 checks in total.
For example, when three glass marbles fall into a box and roll to a stop, we separately assess the sound of glass marbles (15 points), three distinct impacts (12 points), and subsequent rolling (8 points).

Each TTM prompt contributes three checks, covering the absence of vocals, instrumentation, and musical style, for 150 checks in total.
The instrumentation check requires all specified instrument types to be audible.
When the prompt names no instruments, any instrumental or electronic performance qualifies.

\begin{table}[!ht]
\centering
\captionsetup{skip=4pt}
\caption{Example scoring rubrics for TTA and TTM.}
\label{tab:rubric-examples}
\begingroup
\small
\setlength{\tabcolsep}{4pt}
\renewcommand{\arraystretch}{1.10}
\begin{tabular*}{\linewidth}{@{\extracolsep{\fill}}llr@{}}
\toprule
\textbf{Task} & \textbf{Evaluation criterion} & \textbf{Max. points}\\
\midrule
TTA & Sound of glass marbles & 15\\
    & Three distinct impacts & 12\\
    & Subsequent rolling & 8\\
\midrule
TTM & Absence of vocals & 5\\
    & Specified instruments & 15\\
    & Requested musical style & 10\\
\bottomrule
\end{tabular*}
\endgroup
\end{table}

\paragraph{Model-Based Scoring.}
For each check $j$ in prompt $i$, we obtain the probability $p_{ij}$ of an affirmative answer from the yes/no logits of AnyAudio-Judge-30B~\citep{li2026anyaudiojudge}.
We weight each probability by its assigned points $w_{ij}$ and combine the resulting checklist score with normalized audio--text similarity $\hat{s}_i$ to compute instruction adherence.
\[
 A_i=w_s\hat{s}_i+\sum_{j=1}^{K_i}w_{ij}p_{ij},
\]
where $K_i$ denotes the number of checks and $w_s$ denotes the weight of audio--text similarity.
For TTA, CLAP~\citep{wu2023large} and the checklist contribute up to 15 and 35 points, respectively.
For TTM, MuQ-MuLan~\citep{zhu2025muq} and the checklist contribute up to 20 and 30 points, respectively.

\subsection{Score Normalization and Aggregation}
\label{app:normalization}

\paragraph{Metric Normalization.}
To accommodate heterogeneous evaluation metrics, we normalize their outputs to a common scale before applying the weights in Table~\ref{tab:gen-metrics}.
Given a raw metric $m$ with lower and upper bounds $\ell$ and $u$, we compute its normalized value as
\[
 \hat{m}=\operatorname{clip}\!\left(\frac{m-\ell}{u-\ell},0,1\right).
\]
We use $[0,5]$ for DNSMOS-BAK~\citep{reddy2022dnsmos}, NISQA~\citep{mittag2021nisqa}, and \mbox{UTMOSv2}~\citep{baba2024t05}, $[1,10]$ for Audiobox production quality (PQ) and content enjoyment (CE)~\citep{tjandra2025aes}, and $[1,5]$ for SingMOS-Pro~\citep{tang2026singmos}.

For CLAP, we estimate the normalization bounds using 100 audio clips from an independent development set.
The mean cosine similarities of mismatched and matched audio--text pairs are 0.0856 and 0.5930, respectively.
We directly clip MuQ-MuLan cosine similarity, PAM~\citep{deshmukh2024pam}, and DeEAR expressiveness scores~\citep{lin2025decoding} to $[0,1]$.

\paragraph{Score Aggregation.}
For each generation task, we compute the final score by averaging the sum of instruction adherence $A_i$ and perceptual quality $Q_i$ over all $N=50$ prompts.
\[
 S_{\mathrm{gen}}=\frac{1}{N}\sum_{i=1}^{N}(A_i+Q_i).
\]
Both dimensions contribute up to 50 points.
Failed or invalid outputs receive zero on both dimensions and remain in the denominator.
\par\endgroup

\twocolumn[{
  \begingroup
\centering
\captionsetup{hypcap=false}
\captionof{table}{Generation components for 12 models under the text-only protocol. Points use the weights in Table~\ref{tab:gen-metrics} and include failures. Raw metrics cover valid clips.}
\label{tab:generation-components}
\begingroup
\fontsize{8.3}{9.35}\selectfont
\setlength{\tabcolsep}{2pt}\renewcommand{\arraystretch}{1.00}
\begin{tabular*}{\linewidth}{@{\extracolsep{\fill}}l*{5}{r}@{\hspace{10pt}}*{6}{r}@{}}
\toprule
& \multicolumn{5}{c}{(a) TTS, raw metrics} & \multicolumn{6}{c}{ITTS, points}\\
\cmidrule(r{5pt}){2-6}\cmidrule(l{5pt}){7-12}
Model & CER & WER & BAK & NISQA & UTMOS & Text & APS & BAK & NISQA & UTMOS & DeEAR\\
\midrule
GPT 6.3 Astra & 7.2 & 4.7 & 3.95 & 2.05 & 1.34 & 25.77 & 16.40 & 7.66 & 3.81 & 3.58 & 5.30\\
GPT 6.2 Astra & 28.8 & 11.2 & 3.50 & 1.91 & 1.04 & 21.87 & 16.20 & 6.33 & 3.13 & 2.42 & 6.49\\
GPT 6.2 Sol & 24.4 & 10.7 & 3.70 & 2.19 & 1.15 & 24.39 & 17.80 & 7.06 & 3.75 & 3.28 & 7.17\\
GPT 6.1 Terra & 87.4 & 58.9 & 3.75 & 1.74 & 0.73 & 7.44 & 14.40 & 6.85 & 2.63 & 1.70 & 7.11\\
GPT 6 Luna & 98.7 & 97.3 & 3.07 & 1.44 & 0.55 & 1.01 & 10.40 & 5.83 & 2.33 & 1.50 & 7.33\\
\addlinespace[2pt]
Claude Opus 5.5 & 20.7 & 17.3 & 3.96 & 1.82 & 1.05 & 19.56 & 16.80 & 7.18 & 2.99 & 2.62 & 6.96\\
Claude Sonnet 5.5 & 41.9 & 28.6 & 3.80 & 1.72 & 0.84 & 12.25 & 14.00 & 6.99 & 2.78 & 2.19 & 7.05\\
Claude Haiku 5.5 & 97.7 & 66.7 & 3.55 & 1.46 & 0.60 & 2.44 & 11.80 & 6.20 & 2.53 & 1.76 & 7.06\\
\addlinespace[2pt]
Gemini 4 Neon & 14.4 & 6.0 & 3.98 & 1.85 & 1.09 & 26.93 & 17.60 & 7.56 & 3.43 & 3.07 & 6.93\\
Gemini 4 Carbon & 10.0 & 5.6 & 3.94 & 2.08 & 1.15 & 12.45 & 8.00 & 3.37 & 1.79 & 1.66 & 2.75\\
Gemini 4 Hydrogen & 16.4 & 9.4 & 3.87 & 1.93 & 1.05 & 20.91 & 16.00 & 6.63 & 3.09 & 2.27 & 6.65\\
Gemini 4 Argon & 6.0 & 8.5 & 3.48 & 2.24 & 1.01 & 25.50 & 18.00 & 6.09 & 3.66 & 2.84 & 6.94\\
\bottomrule
\end{tabular*}\par\smallskip
\begin{tabular*}{\linewidth}{@{\extracolsep{\fill}}l*{4}{r}@{\hspace{10pt}}*{6}{r}@{}}
\toprule
& \multicolumn{4}{c}{(b) TTA, points} & \multicolumn{6}{c}{TTM, points}\\
\cmidrule(r{5pt}){2-5}\cmidrule(l{5pt}){6-11}
Model & CLAP & Checks & PQ & PAM & MuQ & No voc. & Inst. & Style & PQ & CE\\
\midrule
GPT 6.3 Astra & 9.99 & 27.95 & 19.58 & 8.55 & 4.04 & 4.55 & 8.73 & 7.52 & 23.37 & 13.04\\
GPT 6.2 Astra & 7.26 & 25.08 & 18.89 & 8.80 & 3.38 & 4.53 & 8.35 & 7.15 & 23.24 & 12.57\\
GPT 6.2 Sol & 6.54 & 22.66 & 18.09 & 6.80 & 3.10 & 4.27 & 7.59 & 7.10 & 21.94 & 12.04\\
GPT 6.1 Terra & 4.45 & 16.34 & 17.03 & 7.84 & 2.47 & 4.45 & 7.75 & 6.58 & 22.23 & 11.20\\
GPT 6 Luna & 4.59 & 16.19 & 16.53 & 6.39 & 2.25 & 4.41 & 6.65 & 6.01 & 21.15 & 10.11\\
\addlinespace[2pt]
Claude Opus 5.5 & 4.81 & 15.47 & 17.25 & 7.76 & 2.93 & 4.62 & 7.41 & 6.23 & 23.15 & 11.33\\
Claude Sonnet 5.5 & 4.30 & 13.94 & 15.96 & 7.61 & 2.51 & 4.44 & 6.95 & 6.08 & 22.20 & 10.74\\
Claude Haiku 5.5 & 4.21 & 14.10 & 15.45 & 6.55 & 2.61 & 4.60 & 7.61 & 5.93 & 22.07 & 10.07\\
\addlinespace[2pt]
Gemini 4 Neon & 6.90 & 23.07 & 18.84 & 8.42 & 3.322 & 4.435 & 8.122 & 7.219 & 22.784 & 12.205\\
Gemini 4 Carbon & 7.88 & 25.56 & 18.89 & 8.80 & 2.632 & 4.343 & 8.629 & 7.529 & 22.319 & 11.706\\
Gemini 4 Hydrogen & 5.94 & 18.87 & 18.11 & 10.33 & 2.613 & 4.250 & 6.431 & 6.339 & 21.338 & 11.009\\
Gemini 4 Argon & 6.19 & 21.92 & 17.37 & 7.71 & 2.534 & 4.061 & 7.418 & 6.618 & 20.607 & 10.994\\
\bottomrule
\end{tabular*}\par\smallskip
\begin{tabular*}{\linewidth}{@{\extracolsep{\fill}}l*{5}{r}@{\hspace{10pt}}*{6}{r}@{}}
\toprule
& \multicolumn{5}{c}{(c) S2I, raw metrics} & \multicolumn{6}{c}{SVS, raw metrics}\\
\cmidrule(r{5pt}){2-6}\cmidrule(l{5pt}){7-12}
Model & Strict & P+O & Recall & PQ & CE & ZH-CER & EN-CER & Pitch & Voice & CE & MOS\\
\midrule
GPT 6.3 Astra & 17.2 & 58.7 & 36.0 & 7.79 & 5.85 & 39.0 & 5.3 & 90.1 & 72.0 & 4.97 & 3.39\\
GPT 6.2 Astra & 15.8 & 43.2 & 30.4 & 7.76 & 5.66 & 136.2 & 9.6 & 92.6 & 60.4 & 5.12 & 3.28\\
GPT 6.2 Sol & 17.9 & 52.4 & 32.7 & 7.66 & 5.56 & 112.3 & 7.8 & 92.1 & 56.2 & 4.95 & 3.00\\
GPT 6.1 Terra & 14.5 & 34.6 & 32.5 & 7.74 & 5.46 & 271.9 & 71.9 & 89.6 & 60.0 & 4.75 & 2.50\\
GPT 6 Luna & 8.5 & 34.1 & 16.1 & 7.34 & 4.78 & 113.7 & 95.1 & 88.7 & 51.1 & 4.91 & 2.03\\
\addlinespace[2pt]
Claude Opus 5.5 & 13.8 & 37.8 & 34.3 & 7.61 & 5.05 & 277.2 & 38.1 & 86.3 & 49.0 & 4.08 & 2.57\\
Claude Sonnet 5.5 & 9.3 & 31.0 & 18.2 & 7.57 & 4.57 & 192.6 & 168.4 & 84.2 & 47.9 & 3.99 & 2.36\\
Claude Haiku 5.5 & 5.6 & 21.1 & 21.5 & 7.65 & 5.01 & 314.0 & 92.4 & 86.9 & 44.9 & 4.46 & 2.03\\
\addlinespace[2pt]
Gemini 4 Neon & 15.9 & 46.1 & 27.3 & 7.60 & 5.74 & 44.7 & 2.1 & 91.4 & 79.1 & 4.51 & 3.67\\
Gemini 4 Carbon & 17.6 & 56.4 & 27.0 & 7.60 & 5.60 & 38.5 & 4.9 & 92.9 & 53.3 & 4.65 & 3.71\\
Gemini 4 Hydrogen & 10.0 & 43.1 & 25.5 & 7.61 & 5.42 & 134.4 & 9.7 & 92.0 & 58.7 & 4.43 & 2.91\\
Gemini 4 Argon & 16.1 & 50.0 & 27.6 & 7.46 & 5.30 & 56.3 & 3.5 & 91.8 & 48.9 & 4.31 & 3.13\\
\bottomrule
\end{tabular*}\par
\endgroup
\endgroup

  \vspace{\dbltextfloatsep}
}]

\section{Additional Experimental Results}
\label{app:results}

\subsection{Generation Scores by Component}
\label{app:components}
Table~\ref{tab:generation-components} reports Mandarin CER and English WER for TTS. Error rates, F1, recall, pitch accuracy, and voice match rates are percentages.
P+O denotes pitch--onset F1, APS measures attribute adherence, and UTMOS and MOS refer to UTMOSv2 and SingMOS-Pro, respectively.
\newpage
\noindent For Gemini~4 models, MiniMax M4, and Qwen4 Max, we estimate TTM scores for both renderers by applying the scoring functions to rounded means over valid clips and multiplying by the valid fraction.
Clipping the mean MuQ similarity can underestimate the mean of individually clipped similarities.

\twocolumn[{
  \begingroup
\centering
\captionsetup{hypcap=false}
\captionof{table}{Generation by renderer. Csound renders TTS, ITTS, TTA and SVS. FluidSynth renders MIDI for TTM and S2I. TTS diagnostics use rendered clips, with Mandarin CER and English WER in percent. Carbon's Csound error rate averages both languages over valid clips.}
\label{tab:full-renderers}
\begingroup
\fontsize{7.9}{8.9}\selectfont
\setlength{\tabcolsep}{1.8pt}\renewcommand{\arraystretch}{1.00}
\begin{tabular*}{\linewidth}{@{\extracolsep{\fill}}ll*{6}{r}crrr@{}}
\toprule
& & \multicolumn{6}{c}{Generation scores $\uparrow$} & \multicolumn{4}{c}{TTS diagnostics}\\
\cmidrule(lr){3-8}\cmidrule(l){9-12}
Model & Renderer & TTS & ITTS & TTA & TTM & S2I & SVS & CER / WER$\downarrow$ & BAK$\uparrow$ & NISQA$\uparrow$ & UTMOSv2$\uparrow$\\
\midrule
\multirow{2}{*}{GPT 6.3 Astra} & Spectrogram & 64.49 & 62.52 & 66.07 & 61.24 & 51.07 & 66.14 & 7.2 / 4.7 & 3.95 & 2.05 & 1.34\\
 & Csound / MIDI & 57.86 & -- & 66.94 & 69.94 & -- & -- & 46.5 / 32.5 & 4.14 & 2.89 & 1.59\\
\multirow{2}{*}{GPT 6.2 Astra} & Spectrogram & 58.82 & 56.43 & 60.03 & 59.21 & 46.17 & 59.60 & 28.8 / 11.2 & 3.50 & 1.91 & 1.04\\
 & Csound / MIDI & 49.34 & 58.43 & 59.52 & 70.60 & 74.60 & 54.62 & 58.5 / 48.7 & 4.08 & 2.67 & 1.48\\
\multirow{2}{*}{GPT 6.2 Sol} & Spectrogram & 63.18 & 63.46 & 54.09 & 56.05 & 47.69 & 58.35 & 24.4 / 10.7 & 3.70 & 2.19 & 1.15\\
 & Csound / MIDI & 46.82 & 58.09 & 61.68 & 68.06 & 74.46 & 53.79 & 59.9 / 49.7 & 4.06 & 2.44 & 1.33\\
\multirow{2}{*}{GPT 6.1 Terra} & Spectrogram & 33.79 & 40.13 & 45.67 & 54.68 & 45.35 & 47.24 & 87.4 / 58.9 & 3.75 & 1.74 & 0.73\\
 & Csound / MIDI & 34.20 & 44.42 & 54.25 & 70.16 & 74.27 & 53.93 & 88.6 / 71.6 & 3.88 & 2.44 & 1.18\\
\multirow{2}{*}{GPT 6 Luna} & Spectrogram & 19.41 & 28.39 & 43.70 & 50.58 & 36.43 & 38.23 & 98.7 / 97.3 & 3.07 & 1.44 & 0.55\\
 & Csound / MIDI & 22.27 & 33.01 & 51.40 & 61.34 & 74.17 & 49.28 & 100.3 / 989.3 & 3.68 & 2.02 & 1.02\\
\addlinespace[0.9pt]
\multirow{2}{*}{Claude Opus 5.5} & Spectrogram & 61.95 & 56.11 & 45.30 & 55.67 & 44.63 & 46.71 & 20.7 / 17.3 & 3.96 & 1.82 & 1.05\\
 & Csound / MIDI & 41.69 & 52.76 & 51.78 & 67.41 & 74.27 & 58.64 & 71.2 / 51.0 & 3.96 & 2.25 & 1.27\\
\multirow{2}{*}{Claude Sonnet 5.5} & Spectrogram & 38.91 & 45.25 & 41.81 & 52.91 & 34.40 & 38.21 & 41.9 / 28.6 & 3.80 & 1.72 & 0.84\\
 & Csound / MIDI & 35.70 & 49.51 & 50.63 & 56.51 & 72.53 & 54.87 & 84.8 / 57.1 & 3.92 & 2.33 & 1.19\\
\multirow{2}{*}{Claude Haiku 5.5} & Spectrogram & 25.07 & 31.80 & 40.31 & 52.89 & 38.59 & 38.02 & 97.7 / 66.7 & 3.55 & 1.46 & 0.60\\
 & Csound / MIDI & 25.56 & 36.20 & 50.72 & 67.92 & 73.64 & 53.45 & 96.3 / 320.2 & 3.64 & 2.11 & 1.20\\
\addlinespace[0.9pt]
\multirow{2}{*}{Gemini 4 Neon} & Spectrogram & 66.71 & 65.52 & 57.24 & 58.09 & 46.72 & 58.35 & 14.4 / 6.0 & 3.98 & 1.85 & 1.09\\
 & Csound / MIDI & 60.15 & 58.30 & 62.66 & 70.60 & 73.42 & 60.29 & 40.8 / 26.4 & 4.11 & 2.89 & 1.65\\
\multirow{2}{*}{Gemini 4 Carbon} & Spectrogram & 67.31 & 30.03 & 61.14 & 57.16 & 47.28 & 39.98 & 10.0 / 5.6 & 3.94 & 2.08 & 1.15\\
 & Csound / MIDI & 62.52 & 62.68 & 62.72 & 67.34 & 74.17 & 61.82 & 25.1 & 4.11 & 2.66 & 1.48\\
\multirow{2}{*}{Gemini 4 Hydrogen} & Spectrogram & 61.24 & 55.55 & 53.26 & 51.98 & 43.28 & 52.73 & 16.4 / 9.4 & 3.87 & 1.93 & 1.05\\
 & Csound / MIDI & 51.12 & 55.55 & 57.91 & 69.62 & 72.62 & 60.22 & 62.2 / 35.8 & 4.08 & 2.63 & 1.49\\
\multirow{2}{*}{Gemini 4 Argon} & Spectrogram & 63.37 & 63.04 & 53.20 & 52.23 & 41.35 & 53.56 & 6.0 / 8.5 & 3.48 & 2.24 & 1.01\\
 & Csound / MIDI & 61.87 & 63.15 & 57.13 & 62.87 & 72.28 & 62.52 & 29.8 / 25.4 & 4.09 & 2.83 & 1.44\\
\addlinespace[0.9pt]
\multirow{2}{*}{Grok 4.7} & Spectrogram & 34.39 & 41.12 & 45.43 & 55.39 & 39.74 & 41.93 & 79.3 / 56.3 & 3.46 & 1.74 & 0.87\\
 & Csound / MIDI & 37.67 & 45.70 & 53.56 & 68.43 & 73.04 & 55.40 & 78.6 / 290.9 & 3.99 & 2.58 & 1.25\\
\multirow{2}{*}{GLM 5.4} & Spectrogram & 29.52 & 34.09 & 40.04 & 52.22 & 39.30 & 41.68 & 83.6 / 62.8 & 3.49 & 1.34 & 0.82\\
 & Csound / MIDI & 27.74 & 41.17 & 53.16 & 5.72 & 65.86 & 54.34 & 92.3 / 297.0 & 3.62 & 1.89 & 1.07\\
\multirow{2}{*}{GLM 5.3 Flash} & Spectrogram & 27.15 & 31.46 & 32.98 & 40.14 & 35.11 & 35.59 & 77.3 / 186.0 & 3.30 & 1.27 & 0.73\\
 & Csound / MIDI & 29.40 & 33.15 & 46.07 & 51.62 & 71.54 & 48.28 & 95.1 / 68.0 & 3.74 & 1.95 & 1.05\\
\multirow{2}{*}{MiniMax M4} & Spectrogram & 43.61 & 50.56 & 41.05 & 44.41 & 33.53 & 38.04 & 53.3 / 33.8 & 3.49 & 1.44 & 0.76\\
 & Csound / MIDI & 41.15 & 48.97 & 50.38 & 66.79 & 72.39 & 54.33 & 68.6 / 58.7 & 3.94 & 2.28 & 1.36\\
\multirow{2}{*}{Qwen4 Max} & Spectrogram & 51.01 & 55.77 & 40.91 & 54.01 & 39.52 & 46.68 & 39.3 / 26.2 & 3.85 & 1.60 & 0.93\\
 & Csound / MIDI & 41.31 & 53.56 & 50.54 & 63.51 & 73.79 & 57.61 & 65.1 / 59.7 & 4.01 & 2.27 & 1.30\\
\multirow{2}{*}{DeepSeek V4.1 Flash} & Spectrogram & 32.44 & 33.87 & 43.94 & 52.95 & 40.19 & 39.68 & 74.2 / 64.0 & 3.39 & 1.39 & 0.66\\
 & Csound / MIDI & 33.06 & 43.30 & 54.14 & 62.31 & 73.97 & 51.99 & 88.6 / 288.3 & 3.74 & 2.06 & 1.24\\
\multirow{2}{*}{DeepSeek V4 Pro} & Spectrogram & 27.62 & 35.81 & 43.11 & 48.74 & 36.64 & 38.64 & 76.5 / 74.4 & 3.37 & 1.48 & 0.78\\
 & Csound / MIDI & 26.29 & 36.88 & 53.74 & 59.82 & 73.53 & 48.39 & 94.6 / 198.0 & 3.40 & 2.14 & 1.05\\
\multirow{2}{*}{Kimi K3.1 Pro} & Spectrogram & 41.18 & 38.92 & 40.76 & 44.86 & 41.55 & 40.73 & 60.6 / 33.0 & 3.75 & 1.42 & 0.71\\
 & Csound / MIDI & 34.86 & 44.58 & 53.78 & 63.04 & 69.54 & 54.50 & 87.6 / 67.0 & 3.92 & 2.46 & 1.17\\
\multirow{2}{*}{Seed 2.1 Pro} & Spectrogram & 39.07 & 44.09 & 39.87 & 44.90 & 33.66 & 37.91 & 57.5 / 49.7 & 3.45 & 1.43 & 0.87\\
 & Csound / MIDI & 38.52 & 44.62 & 51.82 & 48.57 & 71.09 & 54.35 & 71.6 / 65.0 & 4.06 & 2.28 & 1.13\\
\multirow{2}{*}{HY4} & Spectrogram & 40.52 & 44.35 & 40.33 & 52.37 & 42.17 & 44.20 & 68.6 / 42.1 & 3.73 & 1.48 & 0.74\\
 & Csound / MIDI & 37.68 & 46.45 & 52.88 & 50.38 & 72.84 & 52.39 & 74.8 / 59.2 & 3.90 & 2.29 & 1.16\\
\multirow{2}{*}{Step 5} & Spectrogram & 28.64 & 26.52 & 28.57 & 27.61 & 30.44 & 19.04 & 82.7 / 70.1 & 3.45 & 1.20 & 0.65\\
 & Csound / MIDI & 23.35 & 34.11 & 48.76 & 28.16 & 67.62 & 51.64 & 98.1 / 82.4 & 3.73 & 2.14 & 1.10\\
\midrule
\multicolumn{12}{@{}l}{\emph{Additional models from the three-modality comparison}}\\
\multirow{2}{*}{Seed 2.1 Lite} & Spectrogram & 22.40 & 29.40 & 41.67 & 43.57 & 37.82 & 37.47 & 87.5 / 89.1 & 3.23 & 1.11 & 0.76\\
 & Csound / MIDI & 25.34 & 29.97 & 49.78 & 63.17 & 72.15 & 38.17 & 97.7 / 426.9 & 3.78 & 2.25 & 1.08\\
\multirow{2}{*}{Qwen3.8 Omni Flash} & Spectrogram & 26.56 & 34.04 & 39.21 & 43.84 & 34.65 & 36.50 & 81.3 / 83.8 & 3.17 & 1.27 & 0.74\\
 & Csound / MIDI & 30.58 & 40.40 & 45.50 & 50.19 & 61.64 & 49.56 & 85.8 / 302.0 & 3.81 & 2.03 & 1.08\\
\midrule
\multirow{2}{*}{Paired mean} & Spectrogram & 44.32 & 44.19 & 46.04 & 51.32 & 40.17 & 43.41 & 54.4 / 46.3 & 3.62 & 1.66 & 0.87\\
 & Csound / MIDI & 40.01 & 47.48 & 54.62 & 59.60 & 72.53 & 54.85 & 75.2 / 147.4 & 3.90 & 2.37 & 1.27\\
\bottomrule
\end{tabular*}
\par\endgroup
\endgroup

  \vspace{\dbltextfloatsep}
}]

\subsection{Alternative Audio Renderers}
\label{app:renderers}
For each metric in Table~\ref{tab:full-renderers}, we compute paired means over models in Table~\ref{tab:main-results} with results for both renderers.
\newpage
\noindent Dashes indicate missing measurements. Insertions can raise WER above 100\%.
For TTS, we use a three-formant Csound voice and instruct models to omit frication noise even for sibilants.

\twocolumn[{
  \begingroup
\centering
\captionsetup{hypcap=false}
\captionof{table}{Understanding scores for numerical spectrograms (CSV) and spectrogram images (PNG).}
\label{tab:full-inputs}
\begingroup
\fontsize{8.2}{9.4}\selectfont
\setlength{\tabcolsep}{1.4pt}\renewcommand{\arraystretch}{1.02}
\begin{tabular*}{\linewidth}{@{\extracolsep{\fill}}l*{12}{r}@{}}
\toprule
& \multicolumn{2}{c}{ASR} & \multicolumn{2}{c}{SQA} & \multicolumn{2}{c}{SEC} & \multicolumn{2}{c}{SED} & \multicolumn{2}{c}{AQA} & \multicolumn{2}{c}{MT}\\
\cmidrule(lr){2-3}\cmidrule(lr){4-5}\cmidrule(lr){6-7}\cmidrule(lr){8-9}\cmidrule(lr){10-11}\cmidrule(l){12-13}
Model & CSV & PNG & CSV & PNG & CSV & PNG & CSV & PNG & CSV & PNG & CSV & PNG\\
\midrule
GPT 6.3 Astra & 34.87 & 5.60 & 73.53 & 61.76 & 94.00 & 84.17 & 67.88 & 59.49 & 65.39 & 63.77 & 84.17 & 80.25\\
GPT 6.2 Astra & 6.24 & 0.85 & 58.82 & 64.71 & 88.00 & 87.83 & 56.25 & 46.05 & 67.47 & 68.92 & 82.03 & 76.88\\
GPT 6.2 Sol & 3.85 & 1.77 & 55.88 & 38.24 & 75.00 & 88.33 & 39.53 & 39.74 & 57.13 & 71.59 & 72.28 & 71.41\\
GPT 6.1 Terra & 0.00 & 0.00 & 23.53 & 11.76 & 66.83 & 59.00 & 34.97 & 30.22 & 45.99 & 55.22 & 51.60 & 53.51\\
GPT 6 Luna & 0.34 & 0.00 & 17.65 & 17.65 & 33.67 & 58.33 & 23.68 & 17.11 & 38.46 & 47.56 & 14.96 & 15.36\\
\addlinespace[2pt]
Claude Opus 5.5 & 0.00 & 0.00 & 41.18 & 32.35 & 67.83 & 54.50 & 24.41 & 16.81 & 69.97 & 64.36 & 67.41 & 53.70\\
Claude Sonnet 5.5 & 0.00 & 0.00 & 8.82 & 2.94 & 11.67 & 8.17 & 20.22 & 4.32 & 28.37 & 21.53 & 34.39 & 26.00\\
Claude Haiku 5.5 & 0.00 & 0.00 & 17.65 & 14.71 & 34.33 & 38.00 & 14.17 & 12.96 & 42.06 & 56.49 & 11.74 & 14.83\\
\addlinespace[2pt]
Gemini 4 Neon & 1.37 & 2.77 & 82.35 & 64.71 & 89.00 & 83.17 & 58.97 & 44.32 & 51.31 & 54.84 & 49.73 & 35.27\\
Gemini 4 Carbon & 0.99 & 0.30 & 79.41 & 58.82 & 84.33 & 82.17 & 70.89 & 57.50 & 47.22 & 62.32 & 38.82 & 15.50\\
Gemini 4 Hydrogen & 0.00 & 0.00 & 64.71 & 38.24 & 80.83 & 82.33 & 48.84 & 36.16 & 46.76 & 66.83 & 60.57 & 15.95\\
Gemini 4 Argon & 0.00 & 1.14 & 70.59 & 44.12 & 86.83 & 80.67 & 49.06 & 47.56 & 61.09 & 64.79 & 68.76 & 24.44\\
\addlinespace[2pt]
Grok 4.7 & 1.65 & 0.15 & 29.41 & 8.82 & 55.83 & 49.00 & 24.87 & 3.43 & 49.26 & 54.41 & 60.34 & 0.38\\
GLM 5.4 & 0.00 & 0.17 & 8.82 & 14.71 & 43.33 & 32.50 & 11.39 & 15.95 & 39.69 & 0.00 & 25.51 & 5.70\\
GLM 5.3 Flash & 1.88 & 1.35 & 20.59 & 11.76 & 39.67 & 36.00 & 11.94 & 11.11 & 42.16 & 3.32 & 20.55 & 2.78\\
MiniMax M4 & 0.85 & 0.34 & 35.29 & 23.53 & 67.00 & 60.67 & 21.18 & 20.00 & 37.27 & 49.86 & 24.52 & 7.86\\
Qwen4 Max & 0.80 & 0.76 & 50.00 & 20.59 & 67.00 & 36.67 & 27.32 & 21.82 & 47.82 & 54.20 & 23.28 & 9.91\\
DeepSeek V4.1 Flash & 0.00 & 0.00 & 26.47 & 8.82 & 56.17 & 31.50 & 24.36 & 20.69 & 48.03 & 1.23 & 24.65 & 0.98\\
DeepSeek V4 Pro & 1.97 & -- & 17.65 & -- & 49.50 & -- & 20.65 & -- & 57.94 & -- & 35.36 & --\\
Kimi K3.1 Pro & 0.99 & 0.00 & 38.24 & 14.71 & 52.17 & 36.33 & 24.44 & 24.14 & 51.94 & 1.23 & 29.02 & 21.78\\
Seed 2.1 Pro & 2.75 & 1.29 & 35.29 & 14.71 & 69.00 & 37.67 & 19.38 & 15.46 & 43.65 & 57.73 & 41.15 & 4.58\\
HY4 & 0.30 & 0.00 & 29.41 & 26.47 & 60.00 & 56.67 & 16.67 & 20.54 & 36.03 & 47.35 & 23.01 & 3.64\\
Step 5 & 0.68 & 0.00 & 26.47 & 14.71 & 30.67 & 22.33 & 13.04 & 2.25 & 35.78 & 48.16 & 15.51 & 0.33\\
\midrule
\multicolumn{13}{@{}l}{\emph{Additional models from the three-modality comparison}}\\
Seed 2.1 Lite & 1.94 & 1.59 & 17.65 & 23.53 & 39.83 & 36.50 & 12.94 & 6.90 & 39.90 & 2.47 & 27.89 & 6.49\\
Qwen3.8 Omni Flash & 1.35 & 0.15 & 17.65 & 8.82 & 47.33 & 46.67 & 19.48 & 12.42 & 33.70 & 49.57 & 39.83 & 2.93\\
\midrule
Paired mean & 2.62 & 0.75 & 40.64 & 27.67 & 61.51 & 54.82 & 31.98 & 25.80 & 47.86 & 46.17 & 42.00 & 24.59\\
\bottomrule
\end{tabular*}
\par\endgroup
\endgroup

  \vspace{\dblfloatsep}
  \begingroup
\centering
\captionsetup{hypcap=false}
\captionof{table}{Qwen3 results for Figure~\ref{fig:qwen-scaling}. We round component scores and totals independently.}
\label{tab:qwen-scaling}
\begingroup
\fontsize{8.2}{10.0}\selectfont
\setlength{\tabcolsep}{1.5pt}
\begin{tabular*}{\linewidth}{@{\extracolsep{\fill}}l*{12}{r}@{}}
\toprule
\multirow{2}{*}{\textbf{Model}} & \multicolumn{4}{c}{\textbf{TTS}} & \multicolumn{4}{c}{\textbf{TTA}} & \multicolumn{2}{c}{\textbf{SEC}} & \multicolumn{2}{c}{\textbf{SQA}} \\
\cmidrule(lr){2-5}\cmidrule(lr){6-9}\cmidrule(lr){10-11}\cmidrule(l){12-13}
 & Valid (\%) & Adherence & Quality & Score & Valid (\%) & Adherence & Quality & Score & Valid (\%) & Score & Valid (\%) & Score \\
\midrule
Qwen3-0.6B & 10.0 & 0.00 & 1.21 & 1.21 & 4.0 & 0.09 & 0.54 & 0.63 & 10.0 & 0.00 & 25.0 & 0.00 \\
Qwen3-1.7B & 10.0 & 0.22 & 1.33 & 1.55 & 10.0 & 0.31 & 1.41 & 1.73 & 10.0 & 2.00 & 47.1 & 5.88 \\
Qwen3-4B & 74.0 & 0.20 & 10.68 & 10.88 & 88.0 & 16.35 & 16.37 & 32.72 & 22.0 & 5.67 & 94.1 & 11.76 \\
Qwen3-8B & 66.0 & 0.20 & 9.38 & 9.58 & 86.0 & 14.46 & 18.68 & 33.14 & 14.0 & 1.67 & 86.8 & 0.00 \\
Qwen3-32B & 84.0 & 0.48 & 12.87 & 13.35 & 98.0 & 16.69 & 20.38 & 37.08 & 78.0 & 19.33 & 89.7 & 11.76 \\
\bottomrule
\end{tabular*}
\par\endgroup
\endgroup

  \vspace{\dbltextfloatsep}
}]

\subsection{Alternative Input Modalities}
\label{app:inputs}
The paired means in Table~\ref{tab:full-inputs} cover the 22 models in Table~\ref{tab:main-results} with both CSV and PNG results.
DeepSeek V4 Pro has CSV results only. We list Seed~2.1 Lite and Qwen3.8 Omni Flash separately. The latter's CSV scores cover all 318 recordings.

\newpage
\subsection{Model Scaling}
\label{app:scaling}
In Table~\ref{tab:qwen-scaling}, \emph{Valid} gives the percentage of programs that render successfully (TTS and TTA) or responses that follow the required format (SEC and SQA).
We average instruction adherence and perceptual quality (50 points each) over all 50 prompts per generation task, assigning \mbox{zero to failures}.

\end{document}